%% file: main.tex
\documentclass[11pt,letterpaper]{article}
\usepackage[margin=1in]{geometry}
\usepackage{microtype}
\usepackage{amsmath,amssymb,amsthm}
\usepackage{stmaryrd}
\usepackage{xcolor}
\usepackage{xspace}
\usepackage{enumitem}
\setlist{itemsep=2pt,topsep=3pt}
\setlist[enumerate]{label=(\roman*)}
\usepackage{booktabs}
\usepackage{tikz}
\usetikzlibrary{arrows.meta,decorations.pathreplacing}
\usepackage{algorithm}
\usepackage[noend]{algpseudocode}
\usepackage[hidelinks]{hyperref}
\usepackage[capitalise,nameinlink]{cleveref}
\crefname{ALG@line}{line}{lines}
\Crefname{ALG@line}{Line}{Lines}
\usepackage{thmtools}
\usepackage{comment}
\usepackage{etoolbox}
\makeatletter
\patchcmd{\ALG@step}{\addtocounter{ALG@line}{1}}{\refstepcounter{ALG@line}}{}{\errmessage{ALG@step patch failed}}
\makeatother

\makeatletter
\providecommand{\theHALG@line}{}
\renewcommand{\theHALG@line}{\thealgorithm.\arabic{ALG@line}}
\makeatother

\algrenewcommand\algorithmicrequire{\textbf{Input:}}
\algrenewcommand\algorithmicensure{\textbf{Output:}}
\algrenewcommand{\algorithmiccomment}[1]{\hfill$\triangleright$~#1}

\newtheorem{theorem}{Theorem}[section]
\newtheorem{lemma}[theorem]{Lemma}
\newtheorem{corollary}[theorem]{Corollary}
\theoremstyle{definition}
\newtheorem{definition}[theorem]{Definition}
\newtheorem{remark}[theorem]{Remark}

\newcommand{\E}{\mathbb{E}}
\newcommand{\iv}[1]{\llbracket#1\rrbracket}
\newcommand*{\bitf}[3]{#1[#2|#3]}
\newcommand*{\tty}{\texttt}
\newcommand*{\eps}{\varepsilon}

\DeclareMathOperator{\lcp}{lcp}
\DeclareMathOperator{\sig}{sig}
\DeclareMathOperator{\msb}{msb}

\DeclareMathOperator{\sgn}{sgn}
\DeclareMathOperator{\pivot}{pivot}
\DeclareMathOperator{\GF}{GF}

\newcommand*{\Sort}{\textup{\textsc{Sort}}\xspace}
\newcommand*{\Code}{\textup{\textsc{Code}}\xspace}
\newcommand*{\Refine}{\textup{\textsc{Refine}}\xspace}
\newcommand*{\Chk}{\textup{\textsc{Check}}\xspace}

\title{Lowering the Word Size for Expected Linear Time Integer Sorting}

\date{}

\begin{document}

\author{Gabriel Marques Domingues\\ \texttt{gm@mail.tau.ac.il}\\ School of Electrical Engineering\\ Tel Aviv University}

\maketitle

\begin{abstract}
We show that $n$ integers of $w=\Omega(\log^2n)$ bits can be sorted in $O(n)$ expected time in Word-RAM with multiplication, which improves the threshold $w=\Omega(\log^2n\log\log n)$ of Belazzougui, Brodal and Nielsen.

We think of integers as $w$-bit strings.
The algorithm is signature sort with variable-length codes instead of signatures:
a symbol gets only as many bits as it needs to be told apart from the other symbols after the same prefix;
the codes have $O(\log n)$ bits in total per string.
Rounds compare every string with a random pivot by labels, which are short hashes of their symbols.
We compute these comparison bits without moving the strings, by replaying the permutations of the earlier rounds with Bene\v{s} networks, at one operation per word and label bit.

Using multiplications, we achieve an even faster replay.
Given a linear circuit of $O(2^mm/\log m)$ gates for the Walsh--Hadamard transform of order $2^m$ (which follows from a recent preprint),
we sort $n$ integers of $w=\Omega(\log^2n/\log\log\log n)$ bits in $O(n)$ expected time.
Here, the replay moves the labels as whole words: masked products sort short chunks inside every word,
a Walsh--Hadamard transform transposes the chunks across words,
and, because the strings are in random order,
almost every word holds a single digit of the label.
\end{abstract}


\section{Introduction}\label{sec:intro}

Sorting $n$ integers of $w$ bits in Word-RAM with multiplication is a classic open problem.
Radix sort takes linear time when $w=O(\log n)$.
Kirkpatrick and Reisch~\cite{KR84} sort in $O(n\log(w/\log n))$ time using a recursion that halves the length of the keys.
Andersson, Hagerup, Nilsson and Raman~\cite{AHNR98} showed that signature sort takes expected linear time when $w\ge\log^{2+\eps}n$ for a constant $\eps>0$.
Han and Thorup~\cite{HT02} sort in $O(n\sqrt{\log(w/\log n)})$ expected time, which is $O(n\sqrt{\log\log n})$ for every $w$, and Han~\cite{han2002deterministic} sorts in $O(n\log\log n)$ deterministic time.
Belazzougui, Brodal and Nielsen~\cite{BBN14} lowered the threshold of $w$ for expected linear time to $w=\Omega(\log^2n\log\log n)$.

We give two results. The first removes the factor $\log\log n$ with the standard operations, using multiplication only for hashing and for packing fields. It keeps the recursion of signature sort, with codes of $O(\log n)$ bits per string in place of signatures, and its cost is moving hash values through recorded permutations, which Bene\v{s} networks do at one operation per word and bit. The second result, given a primitive for Walsh--Hadamard transforms, lowers the threshold by a further factor $\log\log\log n$.

\subsection{Results}\label{sec:results}

\begin{restatable}[Coding sort]{theorem}{ThmCoding}\label{thm:main}
In Word-RAM with multiplication, $n$ integers of $w=\Omega(\log^2n)$ bits are sorted in $O(n)$ expected time.
\end{restatable}
This first result,
as in signature sort, uses multiplication only to hash and to pack fields.
In our second result, we make broader use of multiplication.

Let $p$ be an odd prime.
A \emph{linear circuit} over $\mathbb Z_p$ adds, at each gate, two inputs or earlier gates with factors in $\mathbb Z_p$.
On words whose fields hold numbers modulo $p$, a gate takes $O(1)$ operations, field by field, hence a circuit takes $O(1)$ operations per gate.

The Walsh--Hadamard transform of order $2^m$ over $\mathbb Z_p$ maps $(A_x)_{x\in\{0,1\}^m}$ to $(\hat A_{\hat x})_{\hat x\in\{0,1\}^m}$,
where $\hat A_{\hat x}=\sum_{x}(-1)^{\langle\hat x,x\rangle}A_x$, with $\langle\hat x,x\rangle$ the inner product modulo $2$.
The usual circuit, by $m$ rounds of sums and differences, has $m2^m$ gates.
We will use the following primitive.

\paragraph{The Walsh--Hadamard primitive.}
For every $m\ge2$ and every odd prime $p$, the Walsh--Hadamard transform of order $2^m$ over $\mathbb Z_p$ has a linear circuit over $\mathbb Z_p$ with $O(2^mm/\log m)$ gates, which can be computed in time $2^{O(m)}$.

A recent preprint~\cite[Theorem~5.1]{Ope26} claims more:
for every fixed $\alpha>1/2$, an explicit construction of circuits with $O(2^mm^\alpha)$ gates and rational factors whose denominators are powers of two.
Since $2$ is invertible modulo every odd prime $p$, these are circuits over $\mathbb Z_p$.
Our proof uses only the saving of a factor $\log m$ over the usual circuit, and only for $m=O(\log^{1/5}w\,\log\log w)$.

\begin{restatable}[Sorting by multiplication]{theorem}{ThmAlgebra}\label{thm:algebra}
With the Walsh--Hadamard primitive, in Word-RAM with multiplication, $n$ integers of $w=\Omega(\log^2n/\log\log\log n)$ bits are sorted in $O(n)$ expected time.
\end{restatable}

\noindent Below these thresholds, the splitting of Han and Thorup~\cite{HT02} gives the following (cf.~\cref{sec:reductions}).

\begin{corollary}\label{thm:small}
In Word-RAM with $w$-bit words and multiplication, $n$ integers of $w$ bits, where $\log n\le w\le\log^2n$, can be sorted in expected time $O(n(1+\log(\log^2n/w)))$. With the Walsh--Hadamard primitive, they can be sorted in expected time
\begin{equation*}
O\Bigl(n\Bigl(1+\log\Bigl(1+\frac{\log^2n}{w\log\log w}\Bigr)\Bigr)\Bigr).
\end{equation*}
\end{corollary}

\noindent
Belazzougui, Brodal and Nielsen~\cite[Section~6]{BBN14} combine the same splitting with their packed sorting, and sort in $O(n(\log(\log^2n/w)+\log\log w))$ expected time. \Cref{thm:small} removes the additive $\log\log w=\Theta(\log\log\log n)$. For $w\le\log^2n/2^{\Omega(\sqrt{\log\log n})}$, the bound $O(n\sqrt{\log(w/\log n)})$ of Han and Thorup remains the best known.

\paragraph{Results of independent interest.}
The replays do not depend on sorting. A stable partition of given ranges by keys of at most $\log w$ bits is recorded in $O(\log^5w)$ operations per word of positions, and then replayed on any packed array, either way, in $O(\log w)$ operations per word (\cref{lem:partition}). With multiplication and the Walsh--Hadamard primitive, if $w\le\log^2n$ and the items of every range are in uniformly random order, a partition by the labels of our code procedure, which have $\log^{\Omega(1)}n$ bits, is replayed in $O(1/\log\log w)$ expected operations per word and label bit (\cref{thm:algreplay}), against $O(1)$ with Bene\v{s} networks.

\subsection{Reductions}\label{sec:reductions}

We apply reductions to simplify what we have to prove for \cref{thm:main,thm:algebra}.
Hashing with chaining~\cite{Die96} removes the duplicates, recording their multiplicities, in $O(n)$ expected time, and they are put back after sorting; fewer keys only make a lower bound on $w$ easier to meet.
Thus, we only have to focus on distinct keys.
For $w\ge\log^3n$, signature sort takes $O(n)$ expected time~\cite{AHNR98}. Below $\log^2n$, we split the keys into smaller sets by a lemma of Han and Thorup.

\begin{theorem}[Splitting~{\cite[Theorem~7]{HT02}}]\label{lem:split}
In Word-RAM with multiplication, $n$ integers of $w\ge\log n$ bits can be split, deterministically in $O(n)$ time and space, into sets $X_1,X_2,\dots$ such that every element of $X_i$ is smaller than every element of $X_{i+1}$, and every $X_i$ has at most $\sqrt n$ elements or consists of equal elements.
\end{theorem}

\begin{lemma}\label{lem:widths}
Let $1\le\gamma\le\log w$ be a function of $w$.
Suppose that $n$ integers of $w$ bits, where $\log^2n\le w\gamma$, can be sorted in $O(n)$ expected time. Then $n$ integers of $w$ bits, where $\log n\le w\le\log^2n$, can be sorted in expected time
\begin{equation*}
O\Bigl(n\Bigl(1+\log\Bigl(1+\frac{\log^2n}{w\gamma}\Bigr)\Bigr)\Bigr).
\end{equation*}
\end{lemma}

\begin{proof}
By the first reduction, we may assume that the keys are distinct.
Then, every set of \cref{lem:split} has at most $\sqrt n$ keys.
Let $k=\bigl\lceil\frac12\log\max(1,\log^2n/(w\gamma))\bigr\rceil$.
Apply \cref{lem:split} to the set of keys, then to each of its sets, and so on, for $k$ levels.
The sets of a level are disjoint, hence every level takes $O(n)$ time in total.
By induction on the levels, the sets are ordered, and after $k$ levels every set $X$ has $\log|X|\le2^{-k}\log n$, that is, $\log^2|X|\le4^{-k}\log^2n\le w\gamma$.
Sort every set $X$ in $O(|X|)$ expected time with the given procedure,
and concatenate the sorted sets in their order.
Overall, this takes $O(n(k+1))$ expected time and putting back the duplicates finishes.
\end{proof}

\begin{proof}[Proof of \cref{thm:small}]
For $w\le\log^2n$, $1+\log^2n/w\le2\log^2n/w$. Apply \cref{lem:widths} with $\gamma=1$ and \cref{thm:main}, and with $\gamma=\log\log w$ and \cref{thm:algebra}, because $w\log\log w\ge\log^2n$ implies $w=\Omega(\log^2n/\log\log\log n)$ for $w\le\log^2n$.
\end{proof}

\subsection{Overview}\label{sec:overview}

The algorithm has three layers: the recursion of signature sort around a procedure that gives the strings codes (\cref{sec:scan}), our code procedure, which computes its $O(\log n)$-bit codes in rounds (\cref{sec:codes}), and the replays, which compute the one step of a round that needs the label of another string (\cref{sec:benes,sec:algebra}).

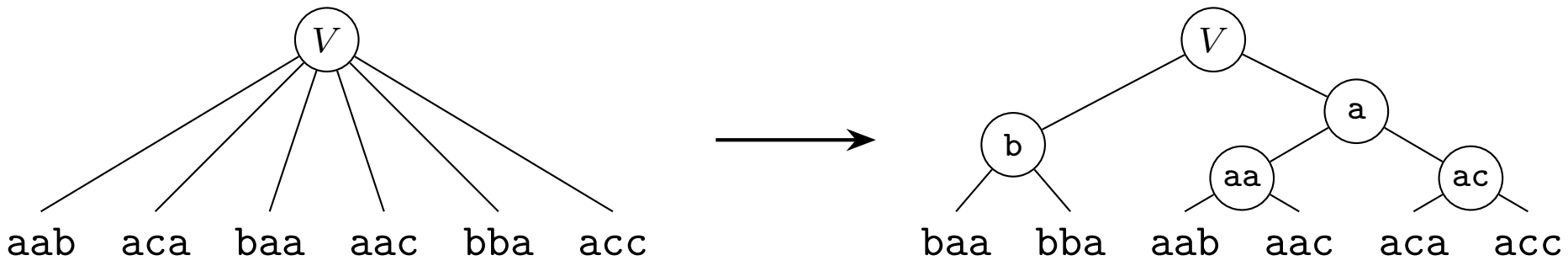
\begin{figure}[ht]
\centering
\begin{tikzpicture}[x=0.9cm,y=0.75cm,
  nd/.style={draw,circle,inner sep=1.2pt,minimum size=0.5cm,font=\scriptsize},
  lf/.style={font=\ttfamily\small,inner sep=2pt,text height=1.6ex,text depth=0.2ex}]
\node[nd] (N) at (2.5,2.1) {$V$};
\foreach \v [count=\x from 0] in {aab,aca,baa,aac,bba,acc}
  \draw (N) -- (\x,0.3) node[lf,below] {\v};
\draw[-{Stealth},thick] (5.9,1.05) -- (7.3,1.05);
\node[nd] (R) at (10.25,2.1) {$V$};
\node[nd] (B) at (8.5,1.0) {\tty{b}};
\node[nd] (A) at (11.5,1.35) {\tty{a}};
\node[nd] (AA) at (10.5,0.65) {\tty{aa}};
\node[nd] (AC) at (12.5,0.65) {\tty{ac}};
\draw (R)--(A) (R)--(B) (A)--(AA) (A)--(AC);
\foreach \v/\p [count=\x from 8] in {baa/B,bba/B,aab/AA,aac/AA,aca/AC,acc/AC}
  \draw (\p) -- (\x,0.3) node[lf,below] {\v};
\end{tikzpicture}
\caption{A group of strings of three symbols, below a node $V$, and an unordered trie of it: an order in which strings with a common prefix are contiguous, with children in any order (here \tty{b} before \tty{a}).}
\label{fig:refine}
\end{figure}

\paragraph{Signature sort.}
Cut every key into $w/\log n$ \emph{characters} of $\log n$ bits.
Signature sort~\cite{AHNR98} cuts these strings into $K$ \emph{symbols} of consecutive characters and builds an \emph{unordered trie} of the keys: a trie whose children are in any order, which makes the keys with a common prefix of symbols contiguous (\cref{fig:refine}).
To order the children of every node, one recursive call sorts the symbols that lead to them, a \emph{group} of shorter strings for every node.
A walk of the trie then lists the keys in sorted order; strings of one character are radix sorted.
To build the trie, signature sort hashes every symbol to a \emph{signature} of $O(\log n)$ bits, which tells all symbols of the call apart with high probability, and sorts the keys by their \emph{codes}, the concatenation of their signatures.
Keys agree on a prefix iff their codes agree on the prefix, and a code has $\Theta(K\log n)$ bits.

\paragraph{Codes.}
We change only the codes. A symbol need not be named among all symbols, only told apart from the other symbols at its node. For a string $u$ of a group, let $B_k$ be the set of strings of the group that share the first $k$ symbols of $u$; thus $B_0$ is the group and $B_K=\{u\}$. Symbol $k$ of $u$ needs about $\log(|B_k|/|B_{k+1}|)$ bits, and the string needs
\begin{equation*}
\sum_{k<K}\log(|B_k|/|B_{k+1}|)=\log|B_0|
\end{equation*}
bits in all, the chain rule of self-information~\cite{BS97,Sei10}.

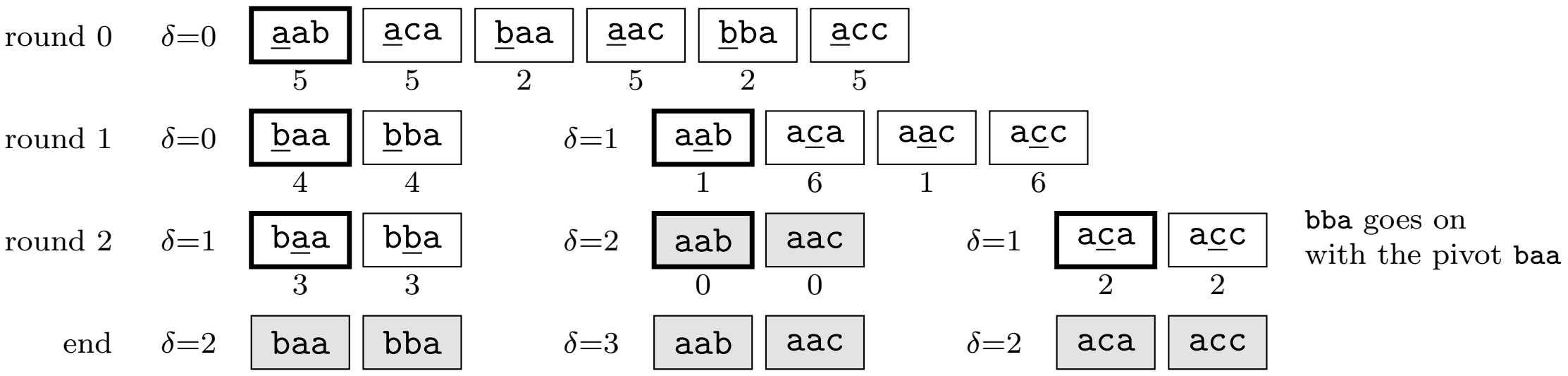
\begin{figure}[ht]
\centering
\begin{tikzpicture}[x=1.05cm,y=0.8cm,
  kid/.style={draw,minimum width=0.92cm,minimum height=0.5cm,inner sep=0pt,font=\ttfamily\small},
  piv/.style={kid,line width=1.3pt}, fin/.style={fill=gray!22},
  note/.style={font=\scriptsize}, dp/.style={note,anchor=east}]
\newcommand*{\bkt}[6][]{\node[dp] at (#2-0.62,#3) {$\delta{=}#4$}; \node[piv,#1] at (#2,#3) {#5}; \node[kid,#1] at (#2+1,#3) {#6};}
\newcommand*{\lbl}[3]{\foreach \l [count=\i from 0] in {#3} \node[note] at (#1+\i,#2-0.52) {$\l$};}
\foreach \t/\y in {round $0$/0,round $1$/-1.2,round $2$/-2.4,end/-3.6} \node[dp] at (-1.55,\y) {\t};
\bkt{0}{0}{0}{\underline{a}ab}{\underline{a}ca}
\foreach \v [count=\x from 2] in {\underline{b}aa,\underline{a}ac,\underline{b}ba,\underline{a}cc} \node[kid] at (\x,0) {\v};
\lbl{0}{0}{5,5,2,5,2,5}
\bkt{0}{-1.2}{0}{\underline{b}aa}{\underline{b}ba} \lbl{0}{-1.2}{4,4}
\bkt{3.6}{-1.2}{1}{a\underline{a}b}{a\underline{c}a}
\node[kid] at (5.6,-1.2) {a\underline{a}c}; \node[kid] at (6.6,-1.2) {a\underline{c}c}; \lbl{3.6}{-1.2}{1,6,1,6}
\bkt{0}{-2.4}{1}{b\underline{a}a}{b\underline{b}a} \lbl{0}{-2.4}{3,3}
\bkt[fin]{3.6}{-2.4}{2}{aab}{aac} \lbl{3.6}{-2.4}{0,0}
\bkt{7.2}{-2.4}{1}{a\underline{c}a}{a\underline{c}c} \lbl{7.2}{-2.4}{2,2}
\node[note,anchor=west,align=left] at (8.85,-2.4) {\tty{bba} goes on\\with the pivot \tty{baa}};
\foreach \x/\d/\u/\v in {0/2/baa/bba,3.6/3/aab/aac,7.2/2/aca/acc} {
  \node[dp] at (\x-0.62,-3.6) {$\delta{=}\d$}; \node[kid,fin] at (\x,-3.6) {\u}; \node[kid,fin] at (\x+1,-3.6) {\v};}
\end{tikzpicture}
\caption{The strings of \cref{fig:refine} in one group, $K=3$, in its first three rounds. Every row shows the buckets before a round as ranges, in the contiguous order of \cref{sec:table}, each with its depth $\delta$ at its left. The symbol at depth $\delta$ is underlined, the label of a string is below it, and the pivot has a thick frame. The strings with the label of their pivot go on to the next depth, and buckets with $\delta\ge K-1=2$ (grey) get the label $0$. In round $2$, \tty{a} and \tty{b} get the same label, $3$, hence \tty{baa} and \tty{bba} end in one bucket, and \Chk drops them (cf.~\cref{sec:check}).}
\label{fig:rounds}
\end{figure}

Our codes are computed in rounds, for all groups at once, as in the multikey quicksort of Bentley and Sedgewick~\cite{BS97} and the forward radix sort of Andersson and Nilsson~\cite{AN94} (cf.~\cref{fig:rounds}).
In round $t$, every string $u$ gets a \emph{label} $\lambda_t[u]$, a hash value of $f$ bits of its symbol at its depth.
The strings of a group whose labels agreed in all rounds so far form a \emph{bucket};
every bucket draws a random \emph{pivot}.
The strings with the same label as the pivot get the \emph{end bit} $\chi_t[u]=1$ and go on to the next symbol, and the others stay.
This code has $O(\log n)$ bits per string, hence the codes can be radix sorted.
Moreover, using $K=\Theta((w/\log n)^{1/3})$ symbols requires at most three levels of the recursion.
There is, however, one difficulty: labels may collide, and then a string goes on with a pivot that has another symbol.
Then the codes agree on a longer prefix than the strings.
To solve this, a scan of the sorted codes drops such strings, which are sorted on their own and merged.

\paragraph{Replays.}
In a round, a string computes its label, its depth and its code depending only on its value, except for the end bit $\chi_t[u]=\iv{\lambda_t[u]=\lambda_t[\pivot_t(u)]}$, which needs the label of another string, namely $\pivot_t(u)$.
The strings stay in place, and our procedure keeps a second order of them (the contiguous order), in which every bucket is a range whose first string is its pivot.
There, an end bit is a copy and a comparison. Every round pushes the labels into the contiguous order through the permutations of the earlier rounds, records one more permutation, which partitions every bucket by label, and pulls the end bits back. See~\cref{fig:history}.
This partition gives the contiguous order of the buckets of the next round.
A \emph{replay} of gain $\gamma$ passes labels through a recorded partition at $1/\gamma$ operations per word and label bit. The labels of round $t$ pass through $t$ partitions.
And because a string has $Rf=2\log n$ label bits, a call costs $O((Rf)^2/(\gamma w))=O(\log^2n/(\gamma w))$ operations per string.
Therefore, sorting takes $O(n(1/\eps+\log^2n/(\gamma w)))$ expected time (cf.~\cref{thm:sortreplay}).

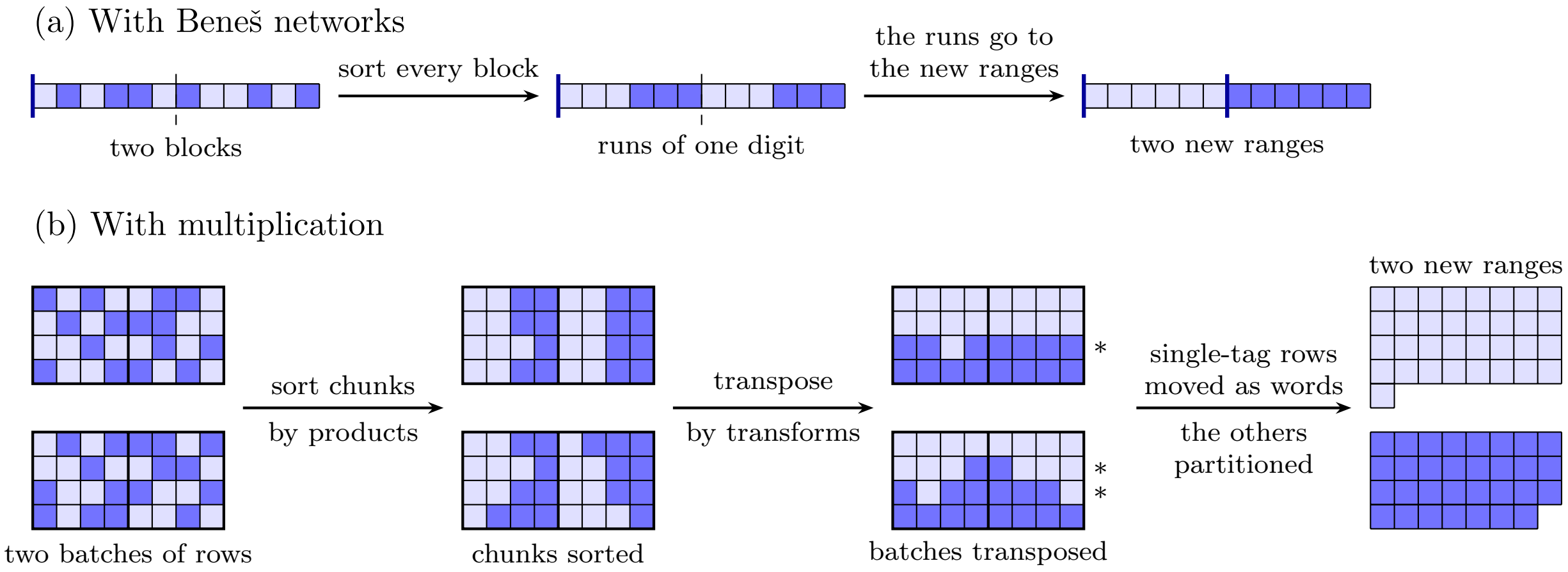
\begin{figure}[ht]
\centering
\begin{tikzpicture}[x=0.247cm,y=0.25cm,
  lt/.style={fill=blue!12}, dk/.style={fill=blue!55},
  note/.style={font=\scriptsize}, head/.style={font=\small,anchor=west},
  fb/.style={very thick,blue!60!black}, arr/.style={-{Stealth[length=1.6mm]},thick}]
\node[head,inner sep=0pt] at (0,3.5) {(a) With Bene\v{s} networks};
\fill[lt] (0,0) rectangle (12,1) (22,0) rectangle (34,1) (44,0) rectangle (56,1);
\fill[dk] (1,0) rectangle (2,1) (3,0) rectangle (5,1) (6,0) rectangle (7,1) (9,0) rectangle (10,1) (11,0) rectangle (12,1)
          (25,0) rectangle (28,1) (31,0) rectangle (34,1) (50,0) rectangle (56,1);
\draw[step=1] (0,0) grid (12,1) (22,0) grid (34,1) (44,0) grid (56,1);
\draw[dashed] (6,-0.7)--(6,1.7) (28,-0.7)--(28,1.7);
\draw[fb] (0,-0.4)--(0,1.4) (22,-0.4)--(22,1.4) (44,-0.4)--(44,1.4) (50,-0.4)--(50,1.4);
\node[note] at (6,-1.6) {two blocks};
\node[note] at (28,-1.6) {runs of one digit};
\node[note] at (50,-1.6) {two new ranges};
\draw[arr] (12.8,0.5) -- node[note,above]{sort every block} (21.2,0.5);
\draw[arr] (34.8,0.5) -- node[note,above,align=center]{the runs go to\\the new ranges} (43.2,0.5);
\begin{scope}[shift={(0,-8.4)}]
\node[head,inner sep=0pt] at (0,3.5) {(b) With multiplication};
\foreach \x in {0,18,36} \fill[lt] (\x,-3) rectangle (\x+8,1) (\x,-9) rectangle (\x+8,-5);
\fill[lt] (56,-3) rectangle (64,1) (56,-4) rectangle (57,-3);
\fill[dk] (0,0) rectangle (1,1) (2,0) rectangle (3,1) (5,0) rectangle (6,1) (6,0) rectangle (7,1) (1,-1) rectangle (2,0) (3,-1) rectangle (4,0) (4,-1) rectangle (5,0) (5,-1) rectangle (6,0) (2,-2) rectangle (3,-1) (5,-2) rectangle (6,-1) (7,-2) rectangle (8,-1) (0,-3) rectangle (1,-2) (3,-3) rectangle (4,-2) (4,-3) rectangle (5,-2) (6,-3) rectangle (7,-2) (20,0) rectangle (21,1) (21,0) rectangle (22,1) (24,0) rectangle (25,1) (25,0) rectangle (26,1) (20,-1) rectangle (21,0) (21,-1) rectangle (22,0) (24,-1) rectangle (25,0) (25,-1) rectangle (26,0) (21,-2) rectangle (22,-1) (24,-2) rectangle (25,-1) (25,-2) rectangle (26,-1) (20,-3) rectangle (21,-2) (21,-3) rectangle (22,-2) (24,-3) rectangle (25,-2) (25,-3) rectangle (26,-2) (36,-2) rectangle (37,-1) (37,-2) rectangle (38,-1) (39,-2) rectangle (40,-1) (40,-2) rectangle (41,-1) (41,-2) rectangle (42,-1) (42,-2) rectangle (43,-1) (43,-2) rectangle (44,-1) (36,-3) rectangle (37,-2) (37,-3) rectangle (38,-2) (38,-3) rectangle (39,-2) (39,-3) rectangle (40,-2) (40,-3) rectangle (41,-2) (41,-3) rectangle (42,-2) (42,-3) rectangle (43,-2) (43,-3) rectangle (44,-2) (1,-6) rectangle (2,-5) (3,-6) rectangle (4,-5) (4,-6) rectangle (5,-5) (5,-6) rectangle (6,-5) (7,-6) rectangle (8,-5) (2,-7) rectangle (3,-6) (5,-7) rectangle (6,-6) (6,-7) rectangle (7,-6) (0,-8) rectangle (1,-7) (3,-8) rectangle (4,-7) (4,-8) rectangle (5,-7) (7,-8) rectangle (8,-7) (0,-9) rectangle (1,-8) (2,-9) rectangle (3,-8) (3,-9) rectangle (4,-8) (6,-9) rectangle (7,-8) (20,-6) rectangle (21,-5) (21,-6) rectangle (22,-5) (23,-6) rectangle (24,-5) (24,-6) rectangle (25,-5) (25,-6) rectangle (26,-5) (21,-7) rectangle (22,-6) (24,-7) rectangle (25,-6) (25,-7) rectangle (26,-6) (20,-8) rectangle (21,-7) (21,-8) rectangle (22,-7) (24,-8) rectangle (25,-7) (25,-8) rectangle (26,-7) (19,-9) rectangle (20,-8) (20,-9) rectangle (21,-8) (21,-9) rectangle (22,-8) (25,-9) rectangle (26,-8) (39,-7) rectangle (40,-6) (40,-7) rectangle (41,-6) (36,-8) rectangle (37,-7) (38,-8) rectangle (39,-7) (39,-8) rectangle (40,-7) (40,-8) rectangle (41,-7) (41,-8) rectangle (42,-7) (42,-8) rectangle (43,-7) (36,-9) rectangle (37,-8) (37,-9) rectangle (38,-8) (38,-9) rectangle (39,-8) (39,-9) rectangle (40,-8) (40,-9) rectangle (41,-8) (41,-9) rectangle (42,-8) (42,-9) rectangle (43,-8) (43,-9) rectangle (44,-8)
          (56,-8) rectangle (64,-5) (56,-9) rectangle (63,-8);
\foreach \x in {0,18,36} {
  \draw[step=1] (\x,-3) grid (\x+8,1) (\x,-9) grid (\x+8,-5);
  \draw[thick] (\x,-3) rectangle (\x+8,1) (\x+4,-3)--(\x+4,1) (\x,-9) rectangle (\x+8,-5) (\x+4,-9)--(\x+4,-5);}
\draw[step=1] (56,-3) grid (64,1) (56,-4) grid (57,-3) (56,-8) grid (64,-5) (56,-9) grid (63,-8);
\foreach \y in {-1.5,-6.5,-7.5} \node[note] at (44.7,\y) {$\ast$};
\draw[arr] (8.8,-4) -- node[note,above]{sort chunks} node[note,below]{by products} (17.2,-4);
\draw[arr] (26.8,-4) -- node[note,above]{transpose} node[note,below]{by transforms} (35.2,-4);
\draw[arr] (46.2,-4) -- node[note,above,align=center]{single-tag rows\\moved as words} node[note,below,align=center]{the others\\partitioned} (55.2,-4);
\node[note] at (4,-10) {two batches of rows};
\node[note] at (22,-10) {chunks sorted};
\node[note] at (40,-10) {batches transposed};
\node[note] at (60,1.8) {two new ranges};
\end{scope}
\end{tikzpicture}
\caption{A partition step by one digit of the labels (light and dark) on a range across blocks, in the contiguous order. (a) \Cref{sec:benes}: a Bene\v{s} network sorts every block by the digit, and the runs of one digit move to the new ranges. (b) \Cref{sec:algebra}: the range is laid out in rows of one word each, cut into chunks of $2^m=4$ positions, and every $2^m$ rows form a batch; the range has two batches. Every chunk is sorted inside its word, every batch is transposed chunk by chunk, up to the order inside its rows, and the single-tag rows of one digit, from both batches, go to its new range, each as one word, and the positions of the other rows ($\ast$) follow, one by one.}
\label{fig:replay}
\end{figure}

We present two replays, one with Bene\v{s} networks and one with masked products and the Walsh--Hadamard primitive.
Both replays split the labels into digits and partition a range by one \emph{digit} of the labels at a time;
the next digit acts inside each of the new ranges.
A range may hold up to $n$ positions, and permuting $L$ positions costs about $\log L$ operations per word.
Both replays cut the positions into \emph{blocks} of $w^2$ consecutive positions and work in two parts.
First, inside every block, they gather the positions with equal digits. Second, they move what they gathered onto the new range of its digit, in pieces copied as whole words.
See~\cref{fig:replay}.

\paragraph{Bene\v{s} networks.}
In the first replay, a digit has $\Theta(\log w)$ bits, and the first part sorts every block by the digit. The block then holds one \emph{run} of consecutive positions for every value of the digit, and the second part copies every run to its place in the new range of its value.
The sort is applied by a \emph{Bene\v{s} network}, $4\log w-1$ layers of masked swaps that apply any permutation of a block.
A layer takes $O(1)$ operations per word, and thus a label array passes the network in $O(\log w)$ operations per word, that is, one operation per word and bit of the digit.
Therefore, $\gamma=\Omega(1)$, and \cref{thm:main} follows.
We emphasize that this is the only part of the algorithm that needs $w=\Omega(\log^2n)$.

\paragraph{Replays with multiplication.}
To pay less than one operation per bit of the digit, the labels move as whole words (\cref{fig:replay}b).
Let $s=\Theta(\log^{1/5}w)$ and $m=s\log s$.
The labels of a range are kept in rows of one word each, a row is cut into chunks of $2^m$ positions, and every $2^m$ consecutive rows form a batch. The step sorts every chunk by its \emph{tag}, the digit, and transposes every batch chunk by chunk, such that row $\nu$ receives position $\nu$ of every sorted chunk.
The ranges are in random order, hence every chunk is a uniform sample of its range, and the sorted chunks of a batch change tag at nearly the same positions.
We show that almost every row then has a single tag (cf.~\cref{lem:remainder}).
The single-tag rows of one digit, from all batches of the range, are gathered on the new range of the digit, each moved as one word.
This is the observation behind Leighton's Columnsort~\cite{Lei85,LLL26}, where earlier steps make the columns alike; here the random order does it.

The step needs a \emph{row layout}: a row kept in one word such that permuting every chunk and transposing a batch take $O(s)$ operations per row (cf.~\cref{thm:algreplay}).
We read a word as $M$ \emph{residues}, polynomials modulo $p$ on which sums, masks and products act separately (\cref{lem:residues}).
A product of two words adds every shift of one word to the other, as in the sketches of fusion trees~\cite{FW93,Dom26}, and masks must keep, for every field, only the shift that moves it to its place.
For this, every field writes its position at $s$ places of its index, chosen by a Reed--Solomon code~\cite{RS60}, and the masks recognize the shift meant for it by the signs of these places (cf.~\cref{lem:permute}).
Thus, a permutation of every chunk takes $O(s)$ products and masks.
With the permutation chosen suitably, the transpose becomes a shear, $(x,y)\mapsto(x\oplus y,y)$, which Walsh--Hadamard transforms across the words compute in $O(m/\log m)=O(s)$ operations per row, with the primitive (cf.~\cref{lem:shear}).
A single-tag row then moves in $O(1)$ operations, and the other rows, a fraction $O(1/\log w)$ in expectation, in $O(\log w)$ each.
Therefore, a step sorts by a digit of $\Theta(m)$ bits in $O(s)$ expected operations per row, hence $\gamma=\Omega(\log\log w)$, and \cref{thm:algebra} follows.

\subsection{Organization}\label{sec:organization}

\Cref{sec:prelim} gives preliminaries on the model, the notation, and standard Word-RAM techniques.
\Cref{sec:scan} states the recursion of signature sort around any code procedure, and builds unordered tries from sorted codes.
\Cref{sec:codes} gives our code procedure, and proves that a replay of gain $\gamma$ sorts in $O(n(1/\eps+\log^2n/(\gamma w)))$ expected time (\cref{thm:sortreplay}).
\Cref{sec:benes,sec:algebra} give the replays with Bene\v{s} networks and with multiplication, respectively, and prove \cref{thm:main,thm:algebra}.
\Cref{sec:conclusion} concludes and lists open problems.

\paragraph{AI disclosure.}
These results were obtained after many discussions using Anthropic's Claude Fable 5.2 and Opus 5.5.
The ideas emerged after several refinements of the problem until a solution was reached via the replay partitions.
Subsequently, we iterated on the solution with Claude and found the improvement by a factor $\log\log w$ of \cref{sec:algebra} via the masked products.
We simplified the exposition and revised the write-up.
We take full responsibility for the content of the paper.

\input{prelim}
\input{tries}
\input{codes}
\input{benes}
\input{algebra}

\section{Conclusion and open problems}\label{sec:conclusion}

We sort in linear expected time for $w=\Omega(\log^2n)$ with the standard operations of the Word-RAM, and, with the Walsh--Hadamard primitive, for $w=\Omega(\log^2n/\log\log\log n)$. We ask two questions.

\paragraph{A larger gain.}
A replay of gain $\gamma$ gives linear expected time for $w=\Omega(\log^2n/\gamma)$ (\cref{thm:sortreplay}).
The Bene\v{s} replay has $\gamma=\Theta(1)$, and we know no replay of gain $\omega(1)$ that only routes.
In \cref{sec:algebra}, $\gamma=\Theta(\log\log w)$: a transpose step sorts by $\Theta(s\log s)$ bits in $O(s)$ operations per row for $s=\log^{\Theta(1)}w$.
These operations are products.
A masked product takes $4s$ products, each of which serves a fraction $\Theta(1/s)$ of the fields of a word, while the circuits claimed in~\cite{Ope26} would make the transforms cheaper than that.
Can a product serve a constant fraction of a word, or a step sort by more bits per product?

\paragraph{Without a contiguous order.}
The replays serve one purpose: every string compares its label with the label of its pivot.
By the proof of \cref{thm:sortreplay}, if the end bits of a call of \Code take $O(1)$ expected time per string, then sorting takes $O(n/\eps)$ expected time for $w\ge\log^{1+\eps}n$.
Can the end bits be computed without moving the labels into a contiguous order?

\bibliographystyle{alpha}
\bibliography{main}

\end{document}

%% file: prelim.tex
\section{Preliminaries}\label{sec:prelim}

\subsection{Model and notation}\label{sec:model}

The Word-RAM has $w$-bit words, $w$ a power of two, and unit-cost addition, subtraction, multiplication, shifts and bitwise Boolean operations.
The full $2w$-bit product of two words takes $O(1)$ operations.
We assume that we have access to random words.
Throughout, $n$ is the number of keys.
For simplicity, we assume that $\log_2n$ is a power of two.

\paragraph{Notation.}
We write $\log(x)=\log_2(x)$, $[k]=\{0,\dots,k-1\}$, and $\iv{P}$ is $1$ if $P$ holds and $0$ otherwise.
Arrays are indexed by square brackets, $X[i]$.
The $i$-th $b$-bit \emph{field} of an integer $x\ge0$, counted from the least significant bits, is $\bitf{x}{i}{b}=\lfloor x/2^{ib}\rfloor\bmod2^b$.
Its bit $i$ is $x[i]=\bitf{x}{i}{1}$.
Bitwise operations are written $\wedge$, $\vee$, $\neg$, $\oplus$, $\ll$ and $\gg$.

\paragraph{Keys.}
By \cref{sec:reductions}, the keys are distinct and $w\le\log^3n$, and thus $\log w\le3\log\log n$.
We write $w=\log^{1+\eps}n$ with $\eps\le2$, and we assume that $n$ is large enough wherever needed.
The constants in the bounds below do not depend on $\eps$, and \cref{thm:main,thm:algebra} need only $\eps\ge3/4$.
Each key is a string of $w/\log n=\log^\eps n$ characters of $\log n$ bits, character $0$ the most significant.

\subsection{Packed arrays}\label{sec:words}

A \emph{packed array} with $b$-bit fields, with $b\le w$ a power of two, is a sequence of words read as one integer $x$, and its field $i$ is $\bitf{x}{i}{b}$.
Costs are given \emph{per word}, and a partly used word counts as a whole one, which adds $O(1)$ per operation.
Fields of $b$ bits for $b$ not a power of two are kept in fields of the next power of two, which changes only constants.
A \emph{mask} is a word, or a packed array, that marks fields: an operation is applied where the mask is $1$.
Let $1_b=\sum_i2^{ib}$ be the word with a one at the lowest bit of every $b$-bit field.
A packed array of $IJ$ fields is also read as a matrix with $I$ rows and $J$ columns, whose entry $[i,j]$ is the field $iJ+j$; a row is a run of $J$ consecutive fields.

\paragraph{Wider and narrower fields.}
Two lemmas change the width of the fields of a packed array.
Widening, by shifts and masks, takes $O(\log w)$ operations per word.
Packing, by multiplications, is its reverse, and it is faster when the widths differ by a large factor.

\begin{lemma}[Widening~\cite{Knu11,War13}]\label{lem:widen}
The fields of a packed array are widened from $b$ to $2^jb$ bits, with zeros in the new bits, in $O(\log w)$ operations per word of the result.
\end{lemma}

\begin{lemma}[Packing~\cite{AHNR98,FW93}]\label{lem:packing}
Let a word hold integers of $b'$ bits in fields of $b$ bits, where $b\ge2b'$.
Then $O(1+\log w/\log(b/b'))$ operations move them to the fields of $b'$ bits of the low bits of the word, in their order.
\end{lemma}

\noindent One multiplication, a shift and a mask make groups of $\lfloor b/b'\rfloor$ consecutive integers contiguous, and the groups are then treated as integers.
This is how signature sort packs the signatures of the fields of a key~\cite[Section~3]{AHNR98}, extending a technique of Fredman and Willard~\cite{FW93}.
A packed array is packed word by word, and the packed words are concatenated in $O(1)$ operations per word.
For $b=2b'$, packing takes $O(\log w)$ operations, as widening does, and for $b\ge w^{\Omega(1)}b'$, it takes $O(1)$.

\paragraph{Tests and copies.}
The next two lemmas compare the fields of packed arrays, and copy fields along ranges of positions.

\begin{lemma}[Field test~\cite{War13}]\label{lem:fieldtest}
For packed arrays $x$ and $y$ with $b$-bit fields, $O(1)$ operations per word compute the mask with all ones in the fields in which $x$ and $y$ differ, and zeros in the others.
\end{lemma}

\begin{proof}
Let $\mu_{\mathrm{top}}=1_b\ll(b-1)$ be the top bits of the fields and $\mu_{\mathrm{low}}=\mu_{\mathrm{top}}-1_b$ their other bits.
For a word $z$ of $x\oplus y$, let
\begin{equation*}
t=\bigl(((z\wedge\mu_{\mathrm{low}})+\mu_{\mathrm{low}})\vee z\bigr)\wedge\mu_{\mathrm{top}}.
\end{equation*}
The sum stays inside every field, and its top bit in a field is set iff the low bits of that field of $z$ are not all zero.
Hence $t$ has the top bit of a field set iff that field of $z$ is nonzero, and $(t\gg(b-1))\cdot(2^b-1)$ is the mask.
\end{proof}
\noindent With $y=0$, the field test marks the nonzero fields of $x$.

Let positions $0,1,\dots$ be cut into ranges, marked by a mask $F$ with a one at their first positions, and let $X$ be a packed array with $b$-bit fields over the positions.
The \emph{range copy} of $X$ gives every position the field at the first position of its range.

\begin{lemma}[Range copy]\label{lem:rangecopy}
The range copy takes $O(\log w)$ operations per word.
\end{lemma}

\begin{proof}
Widen $F$ to $b$ bits (\cref{lem:widen}), and let $\mu_F=F\cdot(2^b-1)$, with all ones in the fields at first positions.
Inside every word, apply the steps
\begin{equation*}
X\gets(X\wedge\mu_F)\vee\bigl((X\ll2^ib)\wedge\neg\mu_F\bigr),\qquad\mu_F\gets\mu_F\vee(\mu_F\ll2^ib)\qquad\text{for }i=0,1,\dots,\log(w/b)-1.
\end{equation*}
By induction on $i$, before step $i$ the marked fields are those with a first position fewer than $2^i$ fields before them in the word, and they hold the field at the last such position: an unmarked field copies the field $2^i$ places before it, and no first position lies between the two.
The fields left unmarked are before every first position of their word.
Word by word in order, they take the last field $v$ of the previous word, by
$X\gets(X\wedge\mu_F)\vee\bigl((v\cdot1_b)\wedge\neg\mu_F\bigr)$.
\end{proof}

\paragraph{Prefixes and sums.}
Two integers that fit a word are compared in $O(1)$ operations.
The most significant set bit $\msb(x)$ of a word $x\ne0$ is computed in $O(1)$ operations, by multiplications and field tests~\cite{FW93,patrascu2014dynamic}.
A \emph{packed string} is a string of $L$ fields of $b$ bits, for any $b$ with $Lb\le w$, kept in the low $Lb$ bits of a word with field $0$ the most significant.

\begin{lemma}[Common prefixes]\label{lem:lcp}
For packed strings $x\ne y$, the number of leading fields on which they agree is computed in $O(1)$ operations.
\end{lemma}

\begin{proof}
Field $j$ occupies the bits $(L-1-j)b$ to $(L-j)b-1$, hence the number is $L-1-\lfloor\msb(x\oplus y)/b\rfloor$.
If $b$ is a power of two, the division is a shift.
Otherwise, it is $\lfloor\msb(x\oplus y)\cdot\lceil w^2/b\rceil/w^2\rfloor$, a multiplication by a fixed integer and a shift, which is exact because $\msb(x\oplus y)<w$.
\end{proof}

\noindent If the fields of a packed string $y$ add up to less than $2^b$, their sum is $\bitf{(y\cdot1_b)}{L-1}{b}$, because the product has no carries between fields.
The sum of the first $t$ fields of $y$ is the sum of the fields of $y\gg(L-t)b$, a packed string of $t$ fields.

\paragraph{Hashing and sorting.}
The last two lemmas hash and sort the fields of a packed array.

\begin{lemma}[Multiplicative hashing~\cite{DHKP97}]\label{lem:signature}
Let $b'\le b$, let $a$ be a uniform odd integer in $[2^b]$, and
\begin{equation*}
\sig(x)=\lfloor(ax\bmod2^b)/2^{b-b'}\rfloor.
\end{equation*}
Then $\sig$ maps $[2^b]$ to $[2^{b'}]$, $\sig(0)=0$, and $\Pr[\sig(x)=\sig(x')]\le2^{1-b'}$ for $x\ne x'$.
\end{lemma}

\noindent In a packed array with $b$-bit fields in which every second field is zero, $\sig$ is applied to all fields, each result taking the place of its argument, in $O(1)$ operations per word: multiply the word by $a$, mask and shift.
A product stays within its field and the zero field above it, because $ax<2^{2b}$.
We can apply this to any packed array by masking even and odd fields.
The results are integers of $b'$ bits in fields of $b$ bits, which \cref{lem:packing} packs.

\begin{lemma}[Packed sorting~\cite{AHNR98}]\label{lem:packsort}
A packed array of at most $w^2$ distinct keys of $b\le w/2$ bits, in fields of $2b$ bits, is sorted in $O(\log^2w)$ operations per word.
\end{lemma}

\noindent Andersson et al.\ sort by merging, with a bitonic merge of two words of sorted fields in $O(\log w)$ operations, after Albers and Hagerup~\cite{albers1997improved}.
Keys in fields of $b$ bits are first widened to fields of $2b$ bits (\cref{lem:widen}).

%% file: tries.tex
\section{Sorting by codes}\label{sec:scan}

This section gives the recursion of signature sort~\cite{AHNR98} using a procedure \Code that gives the strings \emph{codes}.
The requirement is that the common prefixes of these codes are at least those of the strings (cf.~\cref{def:code}).
Sorted codes give an unordered trie of all strings except a few (cf.~\cref{lem:check}) and the recursion sorts with it (cf.~\cref{lem:sorting}).
\cref{lem:levels} gives a sufficient condition on $K$ for a constant number of levels.

\subsection{Unordered tries}\label{sec:tries}

Throughout, the strings at hand have a common number $K_0\le w/\log n$ of characters of $\log n$ bits, $K_0$ a power of two.
They are cut into $K$ symbols of $K_0/K$ characters each, for a power of two $K\le K_0$.
Both $K_0$ and $K$ change between calls of the recursion.
The symbol $k\in[K]$ of a string $u$ is $u_k$, and the $0$-th symbol is the most significant.
A \emph{group} is a nonempty set of distinct strings of $K$ symbols.
For strings $y\ne y'$ of a group, $\lcp(y,y')<K$ is the number of leading symbols on which they agree.
It is computed in $O(1)$ time, because a string is represented as a packed string of $K$ fields of $K_0\log n/K$ bits (cf.~\cref{lem:lcp}).

The \emph{depth} of a set of at least two strings of a group is the number $k<K$ of leading symbols on which all of them agree.

\begin{definition}[Nodes]\label{def:node}
A \emph{node} of depth $k$ from a group is a set $V$ of at least two of its strings that holds every string of the group that agrees with the strings of $V$ on their first $k$ symbols.
Its \emph{branching symbols} are $V_k=\{u_k:u\in V\}$, and its \emph{children} are the sets of its strings with equal symbol $k$.
\end{definition}

\noindent The strings of a node of depth $k$ do not all agree on symbol $k$, hence a node has at least two branching symbols, and one child for each.
A child is a node or a single string, a \emph{leaf}.
The nodes and leaves form the \emph{compressed trie} of the group.
A branching symbol is itself a string of $K_0/K$ characters, hence $V_k$ is a group of shorter strings, which the recursive call of \Sort sorts.
Every node has at least two children, hence a group has fewer nodes than strings, and fewer than twice as many children.

\begin{definition}[Unordered trie]\label{def:trie}
An \emph{unordered trie} of a group is an order $y_1,y_2,\dots$ of it in which every node is contiguous.
Its \emph{lcp array} is $\lcp[i]=\lcp(y_{i-1},y_i)$ for $i>1$.
\end{definition}

\begin{lemma}[Unordered tries]\label{lem:trie}
An order $y_1,y_2,\dots$ of a group is an unordered trie iff
\begin{equation}\label{eq:trie}
\lcp(y_i,y_j)=\min_{i<\ell\le j}\lcp(y_{\ell-1},y_\ell)\qquad\text{for all }i<j.
\end{equation}
\end{lemma}

\begin{proof}
If every node is contiguous, the strings from $y_i$ to $y_j$ lie in the smallest node that holds both, of depth $\lcp(y_i,y_j)$.
Hence every two neighbours among them share this many symbols, and some two differ in the next one, because $y_i$ and $y_j$ do.
Conversely, by \eqref{eq:trie}, every string between two strings of a node $V$ of depth $k$ shares their first $k$ symbols, hence lies in $V$.
\end{proof}

\Sort needs the compressed trie itself: the branching symbols of every node (for the recursive call) and the children of every node in order (for the depth-first search).
As in signature sort, it is built from the lcp array, by a scan with a stack~\cite{AHNR98,GBT84}.

\begin{lemma}[Trie from the lcp array]\label{lem:nodes}
Given the lcp array of an unordered trie $y_1,y_2,\dots$ of a group, the compressed trie of the group, with the children of every node in this order, is built in time linear in the size of the group.
\end{lemma}

\begin{proof}
Let $V$ be a node of depth $k$ with $y_{i-1}\in V$.
Then, $y_i\in V$ iff $\lcp[i]\ge k$.
Moreover, $y_{i-1}$ and $y_i$ lie in distinct children of $V$ iff $\lcp[i]=k$.
Scan $i=2,3,\dots$ with a stack of the nodes found so far that contain $y_{i-1}$, by increasing depth.
At index $i$, let $c$ be the leaf $y_{i-1}$.
While the top node has depth larger than $\lcp[i]$, $y_{i-1}$ is its last string: pop it, add $c$ as its last child, and let $c$ be this node.
Then, if the top node has depth $\lcp[i]$, add $c$ as its next child.
Otherwise, push a new node of depth $\lcp[i]$ with $c$ as its first child, because the strings before $c$ agree with $y_i$ on fewer than $\lcp[i]$ symbols.
After the last index, pop the whole stack in the same way.
Every index pushes at most one node, hence the scan takes linear time.
\end{proof}

\subsection{Tries from codes}\label{sec:check}

Let every string $u$ of a group have a string $\kappa[u]$ over any ordered alphabet, the \emph{code}.
These strings may differ in length, and distinct strings of the group may have equal codes.
For $u\ne v$ in the group, let $\lcp_\kappa(u,v)=\min(\lcp(\kappa[u],\kappa[v]),K-1)$, where $\lcp(\kappa[u],\kappa[v])$ is the number of leading symbols on which $\kappa[u]$ and $\kappa[v]$ agree, and $\infty$ if they are equal.

\begin{definition}[Code]\label{def:code}
The map $\kappa$ is a \emph{code} of the group, and $\kappa[u]$ the code of $u$, if $\lcp(u,v)\le\lcp_\kappa(u,v)$ for all $u\ne v$ in the group.
\end{definition}

\noindent Therefore, the codes agree at least as far as the strings.
A scan of the sorted codes finds where they agree further:
\begin{quote}
\Chk scans a group in sorted order of the codes and keeps a list of strings with its lcp array, both initially empty.
For every string $u$ in this order, if the list is empty, it appends $u$.
Otherwise, let $y$ be the last string of the list.
If $\lcp(y,u)=\lcp_\kappa(y,u)$, it appends $u$ to the list and $\lcp(y,u)$ to the lcp array.
If not, it removes $y$ from the list, with its entry of the lcp array, and drops both $y$ and $u$.
The strings of the final list are \emph{kept}, the others \emph{dropped}.
\end{quote}

\begin{lemma}[Check]\label{lem:check}
For a code $\kappa$ of a group, \Chk returns an unordered trie of the kept strings, with its lcp array.
Every failed test drops two strings with $\lcp(u,v)<\lcp_\kappa(u,v)$, and no string is dropped twice.
Given the group in sorted order of the codes, and $\lcp_\kappa$ of two strings in $O(1)$ time, \Chk takes $O(1)$ time per string.
\end{lemma}
\begin{proof}
Let $y_1,y_2,\dots$ be the kept list.
When $y_i$ was appended, the last string of the list was $y_{i-1}$ and the test succeeded, hence
$\lcp[i]=\lcp(y_{i-1},y_i)=\lcp_\kappa(y_{i-1},y_i)$.
The kept list is in sorted order of the codes, and in this order,
every code between two codes shares their common prefix.
Let $i<j$ and $k=\min_{i<\ell\le j}\lcp[\ell]$.
Every two neighbours from $y_i$ to $y_j$ agree on their first $k$ symbols, hence so do $y_i$ and $y_j$, that is, $\lcp(y_i,y_j)\ge k$.
By the two steps above,
we get $k=\lcp_\kappa(y_i,y_j)$ and,  because $\kappa$ is a code, $\lcp_\kappa(y_i,y_j)\ge\lcp(y_i,y_j)$.
Hence $\lcp(y_i,y_j)=\lcp_\kappa(y_i,y_j)=k$, which is \eqref{eq:trie}.

A failed test finds $\lcp(y,u)\ne\lcp_\kappa(y,u)$, hence $\lcp(y,u)<\lcp_\kappa(y,u)$, because $\kappa$ is a code.
Both strings leave the scan, hence no string is dropped twice.
Every string is tested once, in $O(1)$ time.
\end{proof}

\subsection{The recursion}\label{sec:sort}

A \emph{code procedure} \Code{}$(\mathcal G)$ receives a set $\mathcal G$ of groups of strings of $K_0\ge2$ characters, cuts every string into $K$ symbols, for a power of two $2\le K\le K_0$ that depends only on $K_0$, $n$ and $w$, and returns a code of every group.
We note that $\Code{}$ is allowed to be randomized, and the randomization only affects the running time and the number of dropped strings.

\Sort (\cref{alg:sort}) is the recursion of signature sort~\cite{AHNR98} around a code procedure.
It sorts every group by its codes, \Chk drops the strings whose codes agree too far, and the kept strings are inserted into a trie.
One recursive call sorts the branching symbols of all nodes, which is a group of shorter strings for every node.
This orders the children of every node, and a depth-first search that visits them in this order lists the kept strings in sorted order.
The dropped strings of a group are sorted on their own and merged: a string of $K_0\le w/\log n$ characters fits a word, and two strings are compared in $O(1)$ time.

\begin{algorithm}[ht]
\caption{\Sort$(\mathcal G)$, for a set $\mathcal G$ of groups of distinct strings of $K_0$ characters}\label{alg:sort}
\begin{algorithmic}[1]
\Ensure every group of $\mathcal G$, sorted
\If{$K_0=1$} \Return every group of $\mathcal G$, radix sorted
\EndIf
\State $\kappa\gets\Code(\mathcal G)$ \Comment{a code of every group}\label{line:code-call}
\State sort every group by its codes\label{line:codesort}
\State run \Chk on every group \Comment{an unordered trie of its kept strings, with its lcp array}\label{line:trie}
\State $\mathcal T\gets$ the compressed trie of the kept strings of every group \Comment{\cref{lem:nodes}}\label{line:build}
\State \Sort$\bigl(\{V_k:V\text{ a node of depth }k\text{ of }\mathcal T\}\bigr)$ \Comment{orders the children of every node}\label{line:sort-rec}
\State $\mathcal{G}_0\gets$ the leaves of every trie of $\mathcal T$, by an ordered depth-first search \Comment{the kept strings, sorted}\label{line:walk}
\State $\mathcal{G}_1\gets$ the dropped strings of every group, merge sorted\label{line:dropped}
\State \Return every group, as the merge of its strings in $\mathcal{G}_0$ and in $\mathcal{G}_1$\label{line:merge}
\end{algorithmic}
\end{algorithm}

\begin{lemma}[Recursion]\label{lem:sorting}
The following holds for~\Cref{alg:sort}:
\begin{enumerate}[label=(\roman*)]
\item \Sort$(\mathcal G)$ sorts every group of $\mathcal G$.
\item If $\mathcal G$ has $O(n)$ strings, and $\lcp_\kappa$ of two strings takes $O(1)$ time, then, apart from the code procedure, the sorts of its codes, and the recursive call, it takes $O(1)$ time per string and $O(\log n)$ time per dropped string.
\item The groups of the recursive call have fewer than twice as many strings as $\mathcal G$.
\end{enumerate}
\end{lemma}

\begin{proof}
Correctness is by induction on $K_0$, and $K_0=1$ is a radix sort.
By \cref{lem:check,lem:nodes}, $\mathcal T$ holds the compressed trie of the kept strings of every group.
Let $y<y'$ be kept strings of one group, and $V$ the smallest node that holds both, of depth $k$.
They agree before symbol $k$ and lie in distinct children of $V$, with the branching symbols $y_k<y'_k$.
The recursive call sorts $V_k$, hence the depth-first search visits the child of $y$ first.
The dropped strings are merged in.

For the time, \Chk and the tries take $O(1)$ time per string (\cref{lem:check,lem:nodes}), a shift and a mask extract a branching symbol, and the depth-first search takes $O(1)$ time per node and leaf.
A group with $e$ dropped strings merge sorts them in $O(e\log e)=O(e\log n)$ time, and merges them in time linear in its size.
The groups of the recursive call have one string for every child of a node, and a group has fewer than twice as many children as strings.
\end{proof}

The next lemma counts the levels of the recursion and the overall time.

\begin{lemma}[Levels]\label{lem:levels}
Let a code procedure take $K\ge\min\{K_0,(w/\log n)^{\Omega(1)}\}$.
Then,
\begin{enumerate}
\item  \Sort, called on $n$ distinct keys of $w$ bits, calls the code procedure $O(1)$ times, each time on $O(n)$ strings.
\item If, moreover, $\lcp_\kappa$ of two strings takes $O(1)$ time and \Chk drops an expected fraction $O(1/\log n)$ of the strings of every call, then \Sort takes $O(n)$ expected time apart from the code procedure and the sorts of its codes.
\end{enumerate}

\end{lemma}

\begin{proof}
The first call has $K_0=w/\log n$, and a call divides $K_0$ by $K$.
Hence after $O(1)$ calls, a call has $K=K_0$ and leaves $K_0=1$, which is radix sorted in linear time.
A call at most doubles the number of strings (\cref{lem:sorting}), hence every call has $O(n)$ strings.
Apart from the code procedure and the sort of its codes, a call takes $O(1)$ time per string and $O(\log n)$ per dropped string (\cref{lem:sorting}), which is $O(n)$ in expectation.
\end{proof}

\paragraph{Signature sort in this frame.}
Signature sort~\cite{AHNR98} hashes the symbols by a function $\sig$, and $\kappa[u]=\sig(u_0)\cdots\sig(u_{K-1})$ is a code, with $\lcp=\lcp_\kappa$ if $\sig$ is injective on the symbols of the call, in which case no string is dropped.
This code has $\Theta(K\log n)$ bits, because a signature names a symbol among all symbols of the call, and packed sorting sorts it in linear time for $K=O(w/(\log^2n\log\log n))$.
For $w=\log^{2+\Omega(1)}n$, this $K$ is $(w/\log n)^{\Omega(1)}$, hence signature sort takes expected linear time by \cref{lem:levels}.

Our \Code (\cref{sec:codes}) codes all symbols of a string together in $O(\log n)$ bits, by the chain rule of \cref{sec:overview}.
Hence its codes are radix sorted, and $K$ grows to $\Theta((w/\log n)^{1/3})$ for every $w$.

%% file: codes.tex
\section{Short codes}\label{sec:codes}

This section gives our code procedure \Code for the recursion of \cref{alg:sort}. \Cref{sec:hashes} gives its rounds, which need a pivot per bucket, and \cref{sec:radix} shows that they give a code (cf.~\cref{def:code}) and that \Chk drops few strings. \Cref{sec:table} computes the end bits with a \emph{replay} (cf.~\cref{def:replay}), which \cref{sec:benes,sec:algebra} will construct.
\cref{sec:replay} proves that replays indeed sort (cf.~\cref{thm:sortreplay}).

\paragraph{Parameters.}
The procedure has two parameters, which depend only on $n$ and $w$:
\begin{equation*}
R=2^{\lceil(\eps/3)\log\log n\rceil+3},\qquad f=\lceil{2\log n/R}\rceil.
\end{equation*}
There are $R$ rounds, whose hash values have $f$ bits. Both parameters are powers of two, and $8\log^{\eps/3}n\le R<16\log^{\eps/3}n$. Since $\eps\le2$, also $16\le R<16\log^{2/3}n$ and $f>\frac18\log^{1/3}n$. A string receives $Rf=2\log n$ hash bits in all rounds. Moreover, $w/\log n=\log^\eps n\le(R/8)^3$ and $R^2\log n/w<256\log^{-\eps/3}n$. \Code cuts strings into $K=\min(R/8,K_0)$ symbols.
Thus $2\le K\le R/8$, and $K\ge\min\{K_0,(w/\log n)^{1/3}\}$, as \cref{lem:levels} requires.

\subsection{The rounds}\label{sec:hashes}

The procedure \Code{} receives a set $\mathcal G$ of groups with $O(n)$ strings in total; a symbol has $(K_0/K)\log n$ bits.
If $K_0/K\ge8$, the procedure draws a function $\sig$ from $(K_0/K)\log n$ to $4\log n$ bits by \cref{lem:signature}, and otherwise $\sig$ is the identity.
Either way, the \emph{signature} $\sig(x)$ of a symbol $x$ has at most $4\log n$ bits, since $K_0/K\le4$ if $\sig$ is the identity.
For every round $t<R$, the procedure draws a function $h_t$ from $4\log n$ to $f$ bits by \cref{lem:signature}.
All these choices are independent. Symbol $K-1$ is never compared, because $\lcp<K$.

Before round $t$, every string $u$ has a depth $\delta_t[u]$, and round $t$ gives it the label $\lambda_t[u]=h_t(\sig(u_{\delta_t[u]}))$ of its symbol at that depth, or the label $0$ if $\delta_t[u]\ge K-1$.
The \emph{buckets} of round $t$ are the sets of strings of a group with equal labels in all rounds before $t$.
Every bucket $B$ of round $t$ has a \emph{pivot} $\pivot_t(u)\in B$, the same for all $u\in B$, and the \emph{end bit} $\chi_t[u]=\iv{\lambda_t[u]=\lambda_t[\pivot_t(u)]}$ compares the label of $u$ with that of its pivot.

\begin{algorithm}[ht]
\caption{\Code{}$(\mathcal G)$}\label{alg:code}
\begin{algorithmic}[1]
\Require a set $\mathcal G$ of groups of strings of $K$ symbols, $O(n)$ strings in all
\Ensure a code of every group
\State draw the hash functions $\sig,h_0,\dots,h_{R-1}$\label{line:hashes}
\State $\delta_0[u]\gets0$
\For{$t=0,\dots,R-1$}
\State $\lambda_t[u]\gets h_t\bigl(\sum_{k<K-1}\iv{\delta_t[u]=k}\cdot\sig(u_k)\bigr)$ \Comment{the label}\label{line:label}
\State $\chi_t[u]\gets\iv{\lambda_t[u]=\lambda_t[\pivot_t(u)]}$ \Comment{the end bit}\label{line:end}
\State $\kappa_t[u]\gets(\lambda_t[u],\chi_t[u])$ \Comment{field $t$ of the code}\label{line:code}
\State $\delta_{t+1}[u]\gets\delta_t[u]+\chi_t[u]$ \Comment{the depth}\label{line:depth}
\EndFor
\State \Return the codes $\kappa[u]=(\kappa_0[u],\dots,\kappa_{R-1}[u])$
\end{algorithmic}
\end{algorithm}

The lines that set an array act on every string $u$. \Cref{line:label} computes the label as defined: at most one term of its sum is not zero, and $h_t(0)=0$ (\cref{lem:signature}).
In round $t$, the strings of a bucket with the label of its pivot get the end bit $1$ and go on to the next symbol, and the others get $0$ and stay, in one new bucket for each label. A bucket at depth $K-1$ or more has the label $0$ everywhere, and it stays whole, with end bits $1$.

The code of $u$ is the sequence $\kappa[u]$ of its $R$ \emph{fields} $\kappa_t[u]=(\lambda_t[u],\chi_t[u])$, which \cref{line:code} builds; \cref{sec:radix} shows that it is a code (\cref{def:code}).
The \emph{rounds of $u$ at depth $k$} are the rounds $t$ with $\delta_t[u]=k$.
A cut after every end bit $1$ splits the code into \emph{codewords}, and for $k<K-1$,
the $k$-th codeword consists of the fields of the rounds of $u$ at depth $k$.
Strings of a bucket with equal labels get equal end bits, hence strings $u,v$ of a group are in one bucket before round $t$ iff their codes agree in their first $t$ fields.
The strings of a bucket have equal depths.

The analysis needs only that the pivots are \emph{uniform}: given the hash functions and the end bits of the rounds before $t$, which determine the buckets of round $t$, the pivot of every bucket $B$ of round $t$ is uniformly distributed in $B$,
\begin{equation}\label{eq:pivot}
\Pr\bigl[\pivot_t(u)=v\bigm|\sig,h_0,\dots,h_{R-1},\chi_0,\dots,\chi_{t-1}\bigr]=|B|^{-1}\qquad\text{for all }u,v\in B.
\end{equation}
And given $\sig$ and $h_0,\dots,h_{t-1}$, the pivots of the rounds before $t$ are independent of $h_t,\dots,h_{R-1}$.
This holds because we keep the strings of every bucket in random order and take the first as the pivot.

\subsection{Common prefixes of the codes}\label{sec:radix}

For $\lcp_\kappa$ (recall \cref{sec:check}), we read $\kappa[u]$ as the string of its codewords, and compare codewords field by field.

Suppose that the codes of $u\ne v$ of a group agree on exactly their first $t$ fields.
Before round $t$, the two are in one bucket, with equal cuts, and their labels in round $t$ differ.
Hence, their codes agree on $\delta_t[u]$ codewords and differ in the next one, at field $t$.
Thus, codes sorted by their fields are sorted as strings of codewords.
Moreover, $\delta_t[u]<K-1$, because from depth $K-1$ on, every string gets the label $0$ and the end bit $1$ in every round, and two strings of one bucket never get different fields.
Therefore, we get $\lcp_\kappa(u,v)=\delta_t[u]$.
If the codes were equal, then $\lcp_\kappa(u,v)=K-1$.

\begin{definition}[Bad strings]\label{def:bad}
A codeword of $u$ \emph{ends wrongly} if $\chi_t[u]=1$ in a round $t$ with $k=\delta_t[u]<K-1$, and $u$ and $\pivot_t(u)$ differ in symbol $k$. Then $u$ is \emph{bad} if $\delta_R[u]<K-1$ or a codeword ends wrongly.
\end{definition}

\noindent Intuitively, a codeword ends wrongly when $u$ moves on to the next symbol together with its pivot, because their labels agree, although their symbols differ. That is, the hash $h_t$ collided.

\begin{lemma}[Common prefixes]\label{lem:upper}
For $u\ne v$ in a group, $\lcp(u,v)\le\lcp_\kappa(u,v)$, with equality if neither is bad.
\end{lemma}

\begin{proof}
Let $k=\lcp(u,v)$. While their depth is below $k$, $u$ and $v$ hash the same symbol by the same $h_t$, 
and get equal labels and end bits, and moreover stay in one bucket. Thus, $\lcp_\kappa(u,v)\ge k$.

Now let $\lcp_\kappa(u,v)>k$, and $\delta_R[u],\delta_R[v]\ge K-1$, since otherwise one is bad. Then, in a round before their codes differ, say round $t$, they went on together from depth $\delta_t[u]=k$, with $\chi_t[u]=\chi_t[v]=1$ and the label of $\pivot_t(u)$. Since $u_k\ne v_k$, one of them differs from $\pivot_t(u)$ in symbol $k$, and its codeword ends wrongly.
\end{proof}

\noindent Thus, $\kappa$ is a code of every group, for every outcome of the random choices, and \Code is a code procedure.
Every failed test of \Chk drops two strings with $\lcp<\lcp_\kappa$ (cf.~\cref{lem:check}), one of which is bad, hence the dropped strings are at most twice as many as the bad ones.

Bad strings are rare.
A string stays at its depth in a round only if its pivot has another symbol, and a round removes from its bucket almost all strings with another symbol.
Summed over the depths, the rounds that a string spends follow the chain rule of \cref{sec:overview}, about $\log n/f=R/2$ in all.

\begin{lemma}[Bad strings]\label{lem:bad}
If $\sig$ is injective on the symbols of the strings of $\mathcal G$, every string is bad with probability $O(R\,2^{-f})$.
\end{lemma}
\begin{proof}
Fix a string $u$ and a depth $k<K-1$.
Let $B_k$ be the bucket of $u$ when it reaches depth $k$, and $A_k\subseteq B_k$ the strings whose symbol $k$ is $u_k$.
After $j$ rounds at depth $k$, the bucket of $u$ is $A_k\cup C_j$, where $C_j$ are the strings of $B_k\setminus A_k$ that had the label of $u$ in these rounds.
Since $\sig$ is injective and every round has a fresh hash function, $\E[|C_{j+1}|]\le2^{1-f}\,\E[|C_j|]$  by~\cref{lem:signature}, and the pivot of a round is uniform in the bucket and independent of the hash function of the round, by \eqref{eq:pivot}.

In the next round, $u$ goes on wrongly iff the pivot is in $C_{j+1}$, and too many strings go on with $u$ if the pivot is in $A_k$ and $|C_{j+1}|>|A_k|$.
Given $C_j$, these events have probability at most
\begin{equation*}
\frac{\E[|C_{j+1}|]}{|A_k\cup C_j|}\le2^{1-f}\qquad\text{and}\qquad\frac{|A_k|}{|A_k\cup C_j|}\cdot\frac{2^{1-f}|C_j|}{|A_k|}\le2^{1-f},
\end{equation*}
the second by Markov's inequality on $|C_{j+1}|$, which is independent of the pivot.
Moreover, $u$ stays only if the pivot is in $C_j$, with probability at most $\E[|C_j|]/|A_k|\le2^{(1-f)j}|B_k|/|A_k|$, which is at most $2^{1-f}$ for the least $j\ge1+\log(|B_k|/|A_k|)/(f-1)$.

Over all rounds and depths, none of these events occurs, except with probability $O(R\,2^{-f})$.
Then no codeword of $u$ ends wrongly, $|B_{k+1}|\le2|A_k|$, and $u$ spends at most $3+\log(|B_k|/|A_k|)/(f-1)$ rounds at depth $k$, hence at most
\begin{equation*}
3K+\frac1{f-1}\sum_{k<K-1}\log\frac{2|B_k|}{|B_{k+1}|}\le3K+\frac{K+\log n+O(1)}{f-1}<R
\end{equation*}
rounds before depth $K-1$, because $|B_0|=O(n)$, $K\le R/8$, $\log n\le Rf/2$, and $f$ is large.
Thus $u$ is not bad with probability $1-O(R\,2^{-f})$.
\end{proof}

\subsection{The table}\label{sec:table}

The \Code procedure stores its strings in a table, group by group, every group in a uniformly random order that it draws~\cite{Knu97}, the \emph{shuffled order}.
The index of a string is its \emph{address}, and arrays over the strings are packed arrays over the addresses. All lines of \cref{alg:code} except \cref{line:end} act on them string by string.

For a permutation $\rho$ of positions $0,1,\dots$ and an array $X$ with one field per position, the \emph{push-forward} $\rho_*X$ moves the field at $i$ to $\rho(i)$, and the \emph{pull-back} $\rho^*X$ moves it back:
\begin{equation*}
\rho_*X[\rho(i)]=X[i],\qquad \rho^*X[i]=X[\rho(i)].
\end{equation*}
We say that $X$ \emph{passes} $\rho$, forwards or backwards. Thus $\rho_*X=X\circ\rho^{-1}$ and $\rho^*X=X\circ\rho$, and for two permutations, $(\sigma\circ\rho)_*=\sigma_*\circ\rho_*$ and $(\sigma\circ\rho)^*=\rho^*\circ\sigma^*$.

For \cref{line:end}, \Code keeps a \emph{state} $(\pi,F)$: the \emph{contiguous order}, a permutation $\pi$ of the addresses that puts the address $u$ at the \emph{position} $\pi(u)$, and a mask $F$ that marks the first positions of the \emph{ranges}.
Initially, $\pi$ is the identity and $F$ marks the first addresses of the groups.
An array $X$ over the addresses is $\pi_*X$ over the positions, and an array $\Lambda$ over the positions is $\pi^*\Lambda$ over the addresses.
The strings are never moved: before round $t$, $\pi=\rho_{t-1}\circ\dots\circ\rho_0$ is stored as the permutations $\rho_0,\dots,\rho_{t-1}$ \emph{recorded} in the rounds before $t$, and it is \emph{replayed}, $\pi_*X=(\rho_{t-1})_*\cdots(\rho_0)_*X$ and $\pi^*\Lambda=(\rho_0)^*\cdots(\rho_{t-1})^*\Lambda$.

Let $\varphi(i)$ denote the first position of the range of $i$.
Then $\varphi^*\Lambda$ gives every position the field at the first position of its range, that is, $\varphi^*\Lambda$ is the range copy of $\Lambda$ (\cref{lem:rangecopy}).

\begin{definition}[Partition]\label{def:partition}
Let every position hold a \emph{key}.
A \emph{partition} by the keys is a permutation of every range, determined by $F$ and the keys, after which the positions of every key of a range are contiguous, a \emph{new range}.
The \emph{stable partition} sorts every range stably by key.
\end{definition}

\noindent \Code uses only the ranges, hence it may use any partition.
Partitions are \emph{consecutive} if each partitions the new ranges of the one before.

The pivot of a bucket will be the first string of its range, and it is uniform because the strings of a range are in random order.
Precisely, the ranges are in \emph{random order} if, given the set of strings of every range, the strings of every range are in uniformly random order along it, independently for distinct ranges.
Partitions keep this property.

\begin{lemma}[Random order]\label{lem:random}
Let the ranges be in random order, and let the key at every position be a fixed function of the string at it.
After a partition by the keys, the new ranges are in random order, also given the keys at all positions before the partition.
\end{lemma}
\begin{proof}
Given the keys at the positions, the strings of every key of a range are in uniformly random order on the positions of that key, independently for distinct keys and ranges.
Given these keys, the partition is a fixed permutation, which maps the positions of every key of a range onto a new range.
\end{proof}

\begin{definition}[Replay]\label{def:replay}
Let every position hold a \emph{label} of $f$ bits.
A \emph{replay} of \emph{gain} $\gamma$ records a partition by the labels in $O(\log n/\gamma)$ operations per word of labels.
Suppose that before each partition, the ranges are in random order and the labels are fixed functions of the strings.
Then, with the records, a packed array with $f$-bit fields passes $t$ consecutive partitions, forwards or backwards, in $O(tf/\gamma+\log w)$ expected operations per word, for every $t$,.
\end{definition}

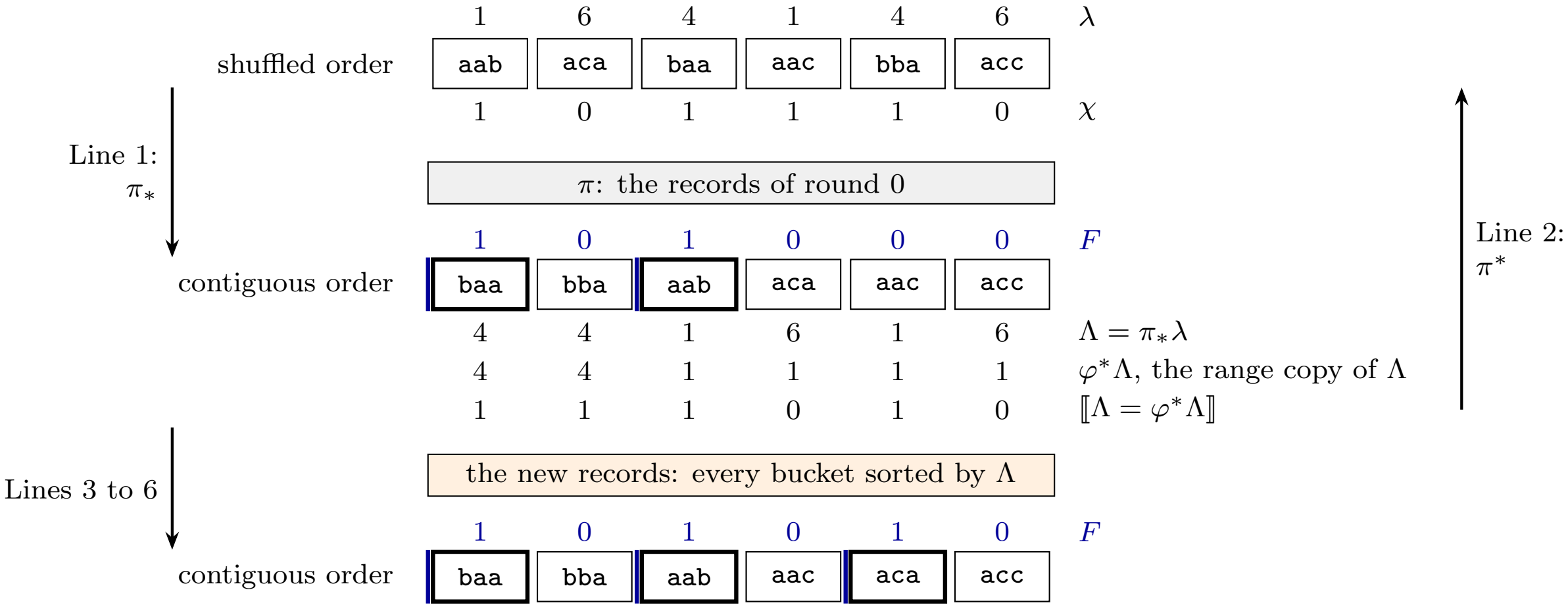
\begin{figure}[ht]
\centering
\begin{tikzpicture}[x=1.05cm,y=0.6cm,
  c/.style={draw,minimum width=0.95cm,minimum height=0.5cm,inner sep=0pt,font=\ttfamily\scriptsize},
  piv/.style={c,line width=1.2pt},
  rec/.style={draw,minimum width=6.3cm,minimum height=0.42cm,font=\scriptsize,inner sep=0pt},
  note/.style={font=\scriptsize},
  arr/.style={-{Stealth[length=1.8mm]},thick},
  fb/.style={very thick,blue!60!black}]
\node[note,anchor=east] at (-0.7,0) {shuffled order};
\foreach \i/\s/\l/\b in {0/aab/1/1,1/aca/6/0,2/baa/4/1,3/aac/1/1,4/bba/4/1,5/acc/6/0} {
  \node[c] at (\i,0) {\s}; \node[note] at (\i,0.8) {$\l$}; \node[note] at (\i,-0.8) {$\b$};}
\node[note,anchor=west] at (5.6,0.8) {$\lambda$};
\node[note,anchor=west] at (5.6,-0.8) {$\chi$};
\node[rec,fill=gray!12] at (2.5,-2.0) {$\pi$: the records of round $0$};
\foreach \i/\x in {0/1,1/0,2/1,3/0,4/0,5/0} \node[note,blue!60!black] at (\i,-2.95) {$\x$};
\node[note,anchor=west,blue!60!black] at (5.6,-2.95) {$F$};
\node[note,anchor=east] at (-0.7,-3.7) {contiguous order};
\foreach \i/\s/\st in {0/baa/piv,1/bba/c,2/aab/piv,3/aca/c,4/aac/c,5/acc/c} \node[\st] at (\i,-3.7) {\s};
\foreach \x in {-0.5,1.5} \draw[fb] (\x,-3.25)--(\x,-4.15);
\foreach \i/\y in {0/4,1/4,2/1,3/6,4/1,5/6} \node[note] at (\i,-4.5) {$\y$};
\node[note,anchor=west] at (5.6,-4.5) {$\Lambda=\pi_*\lambda$};
\foreach \i/\y in {0/4,1/4,2/1,3/1,4/1,5/1} \node[note] at (\i,-5.15) {$\y$};
\node[note,anchor=west] at (5.6,-5.15) {$\varphi^*\Lambda$, the range copy of $\Lambda$};
\foreach \i/\x in {0/1,1/1,2/1,3/0,4/1,5/0} \node[note] at (\i,-5.8) {$\x$};
\node[note,anchor=west] at (5.6,-5.8) {$\iv{\Lambda=\varphi^*\Lambda}$};
\node[rec,fill=orange!12] at (2.5,-6.9) {the new records: every bucket sorted by $\Lambda$};
\foreach \i/\x in {0/1,1/0,2/1,3/0,4/1,5/0} \node[note,blue!60!black] at (\i,-7.85) {$\x$};
\node[note,anchor=west,blue!60!black] at (5.6,-7.85) {$F$};
\node[note,anchor=east] at (-0.7,-8.6) {contiguous order};
\foreach \i/\s/\st in {0/baa/piv,1/bba/c,2/aab/piv,3/aac/c,4/aca/piv,5/acc/c} \node[\st] at (\i,-8.6) {\s};
\foreach \x in {-0.5,1.5,3.5} \draw[fb] (\x,-8.15)--(\x,-9.05);
\draw[arr] (-2.95,-0.4) -- node[note,left,align=right]{\cref{line:push}:\\$\pi_*$} (-2.95,-3.25);
\draw[arr] (-2.95,-6.1) -- node[note,left,align=right]{\crefrange{line:loop}{line:marks}} (-2.95,-8.15);
\draw[arr] (9.4,-5.8) -- node[note,right,align=left]{\cref{line:chi}:\\$\pi^*$} (9.4,-0.4);
\end{tikzpicture}
\caption{Round $1$ of \cref{fig:rounds}. The labels $\lambda$ are pushed forward from the shuffled order through the records of $\pi$ to the contiguous order, where the ranges (blue bars) have their first positions marked in $F$, and the first string of a range (thick) is its pivot. Every position compares its label with $\varphi^*\Lambda$, the label at the first position of its range, which is the label of its pivot, and the result is pulled back as $\chi$. \Refine partitions every range by label, and $F$ marks the new ranges.}
\label{fig:history}
\end{figure}

\noindent Thus, $1/\gamma$ counts operations per word and label bit, and the labels pass a partition while it is recorded.
Fix a replay.
\Code computes \cref{line:end} as $\chi_t\gets\Refine(\lambda_t)$, by \cref{alg:refine}, which also partitions the ranges by the labels, by the permutation $\rho_t$ that it records, as in partition refinement~\cite{PT87}.
\Cref{fig:history} shows a round.

\begin{algorithm}[ht]
\caption{\Refine$(\lambda)$, with state $(\pi,F)$}\label{alg:refine}
\begin{algorithmic}[1]
\Require labels $\lambda$ of $f$ bits over the addresses
\Ensure the end bits; the state partitioned by $\lambda$
\State $\Lambda\gets\pi_*\lambda$ \Comment{the labels over the positions}\label{line:push}
\State $\chi\gets\pi^*\iv{\Lambda=\varphi^*\Lambda}$ \Comment{the end bits}\label{line:chi}
\State $\rho\gets$ a partition by $\Lambda$ \Comment{recorded by the replay, \cref{def:replay}}\label{line:loop}
\State $\Lambda\gets\rho_*\Lambda$
\State $\pi\gets\rho\circ\pi$
\State $F[i]\gets F[i]\vee\iv{\Lambda[i]\ne \Lambda[i-1]}$\label{line:marks}
\State \Return $\chi$
\end{algorithmic}
\end{algorithm}

\begin{lemma}[End bits on the table]\label{lem:table}
Before round $t$, the ranges are the buckets, and they are in random order, given the hash functions and the end bits of the rounds before $t$.
With the first string of its range as the pivot of a bucket, that is, $\pivot_t=\pi^{-1}\circ\varphi\circ\pi$, \Refine$(\lambda_t)$ returns the end bits, and the pivots are uniform.
In particular, \Cref{eq:pivot} holds.
\end{lemma}
\begin{proof}
\Cref{line:chi} compares the label of $u$ with the label at the first position of its range, which is that of $\pivot_t(u)=\pi^{-1}(\varphi(\pi(u)))$, hence \Refine correctly returns the end bits.

The first claim is by induction on $t$.
Before round $0$, the ranges are the groups, shuffled independently of the hash functions.
For the step, fix the hash functions and the end bits of the rounds before $t$.
They determine the depths before round $t$, hence the label of a string in round $t$ is a fixed function of the string.
By \cref{lem:random}, after the partition $\rho_t$ the new ranges are in random order, given the labels at the positions.
A new range holds the strings of a bucket with one label, hence the new ranges, which \cref{line:marks} marks, are the buckets of round $t+1$.
The end bits of round $t$ are determined by the labels at the positions, because a position has the end bit $1$ iff its label is the label at the first position of its range.
Therefore, the new ranges are in random order also given the end bits of round $t$.

By the first claim, the first string of a range is uniform in its bucket, given $\sig,h_0,\dots,h_{t-1}$ and the end bits of the rounds before $t$.
The state before round $t$, with the pivots so far, is a function of the shuffled order, $\sig$ and $h_0,\dots,h_{t-1}$, hence it is independent of $h_t,\dots,h_{R-1}$.
Thus the pivots of the rounds before $t$ are independent of $h_t,\dots,h_{R-1}$, and \eqref{eq:pivot} holds given all hash functions.
\end{proof}

\noindent In fact, given the hash functions and the earlier end bits, the condition of \cref{def:replay} holds before every partition, hence its bound on the expected operations holds given these, and also on average over them.

\subsection{Sorting by replays}\label{sec:replay}

\Cref{fig:table} shows the arrays of \cref{alg:code}, which are packed arrays over the addresses.
The procedure stores the depths, the codes, and the signatures $\sig(u_k)$ of the symbols $k<K-1$ of every string in the table.

\begin{figure}[ht]
\centering
\small
\newcommand*{\eb}[1]{~{\setlength{\fboxsep}{1pt}\setlength{\fboxrule}{0.3pt}\fbox{\tty{#1}}}~}
\begin{tabular}{@{}cc@{\qquad}cc@{\qquad}c@{\qquad}l@{\qquad}cc@{}}
\toprule
address & string & $\sig(u_0)$ & $\sig(u_1)$ & $\delta_2$ & code & $\lambda_2$ & $\chi_2$\\
\midrule
$0$ & \tty{aab} & $\sig(\tty{a})$ & $\sig(\tty{a})$ & $2$ & \tty{5}\eb{1}\tty{1}\eb{1} & $0$ & $1$\\
$1$ & \tty{aca} & $\sig(\tty{a})$ & $\sig(\tty{c})$ & $1$ & \tty{5}\eb{1}\tty{6}\eb{0} & $2$ & $1$\\
$2$ & \tty{baa} & $\sig(\tty{b})$ & $\sig(\tty{a})$ & $1$ & \tty{2}\eb{0}\tty{4}\eb{1} & $3$ & $1$\\
$3$ & \tty{aac} & $\sig(\tty{a})$ & $\sig(\tty{a})$ & $2$ & \tty{5}\eb{1}\tty{1}\eb{1} & $0$ & $1$\\
$4$ & \tty{bba} & $\sig(\tty{b})$ & $\sig(\tty{b})$ & $1$ & \tty{2}\eb{0}\tty{4}\eb{1} & $3$ & $1$\\
$5$ & \tty{acc} & $\sig(\tty{a})$ & $\sig(\tty{c})$ & $1$ & \tty{5}\eb{1}\tty{6}\eb{0} & $2$ & $1$\\
\bottomrule
\end{tabular}
\caption{The table of the strings of \cref{fig:rounds} in round $2$, one row per address, in the shuffled order. Every column is a packed array over the addresses. A code is shown as the labels of the rounds so far, each followed by its end bit in a box; it is stored as one number. \Cref{line:label} selects the signature of the symbol at the depth; symbol $2$ has no signature, since symbol $K-1$ is never compared. In this round \tty{bba} goes on with the pivot \tty{baa}.}
\label{fig:table}
\end{figure}

The signatures are in $K-1$ arrays with fields of $8\log n$ bits whose upper halves are zero, as hashing requires (\cref{lem:signature}).
\Cref{line:label} selects, for every $k<K-1$, the signatures of the strings with $\delta_t[u]=k$, by a field test (\cref{lem:fieldtest}), adds them up, applies $h_t$, and packs the labels into fields of $f$ bits (\cref{lem:packing}).
The code of $u$ is stored as one integer of $R$ fields of $f+1$ bits, round $0$ highest, whose field $t$ holds $\lambda_t[u]$ followed by $\chi_t[u]$.
\Cref{line:code} appends a field by a shift and an addition, and \cref{line:depth} is an addition.

A code has $R(f+1)=2\log n+R=O(\log n)$ bits, hence \Sort sorts the codes by radix sort.
\Chk computes $\lcp_\kappa(u,v)$ in $O(1)$ time.
If the codes are equal, it is $K-1$.
Otherwise, the codes are packed strings of $R$ fields of $f+1$ bits, which agree on exactly their first $t$ fields, for some $t$ (\cref{lem:lcp}), and $\lcp_\kappa(u,v)$ is the number of end bits $1$ in these fields (\cref{sec:radix}).
This is the sum of the first $t$ fields of $\kappa[u]\wedge1_{f+1}$, which is at most $R<2^{f+1}$ (\cref{sec:words}).

\begin{lemma}[Cost of \Code]\label{lem:cost}
With a replay of gain $\gamma$ and $w=\log^{1+\eps}n$, the procedure \Code on $O(n)$ strings and the radix sort of its codes take expected time $O(n(1/\eps+\log^2n/(\gamma w)))$.
\end{lemma}
\begin{proof}
The shuffle takes $O(n)$ expected time~\cite{Knu97}, and the radix sort $O(1)$ time per string.
The procedure makes $(\log n)^{O(1)}$ operations on arrays, and partly used words add $O(1)$ time to each, $O(n)$ in all.
We count the other operations per string.

The signatures take $O(1/\eps)$ operations, as shown below.
A round takes $O(K)$ passes, widenings, and packings over arrays with fields of $8\log n$ bits, that is, $O(K\log n\log w/w)$ operations (cf.~\Cref{lem:widen,lem:packing}).
Per word of labels, a round takes $O(tf/\gamma+\log w)$ expected operations to push $\lambda_t$ forward and the end bits back through the $t$ partitions of $\pi$, $O((\log n+f)/\gamma)$ for $\rho_t$, and $O(\log w)$ for the range copy, the comparison and the marks of $F$ (\cref{def:replay,lem:table}).
Per string, a word of labels is $f/w$ of a word, hence round $t$ takes $O(K\log n\log w/w)$ operations on the arrays and $O\bigl((f/w)((tf+\log n)/\gamma+\log w)\bigr)$ on the labels.
Summed over the $R$ rounds, with $K\le R/8$, this is
\begin{equation*}
O\Bigl(R\cdot\frac{K\log n\log w}{w}+\frac{(Rf)^2+Rf\log n}{\gamma w}+\frac{Rf\log w}{w}\Bigr)=O\Bigl(\frac1\eps+\frac{\log^2n}{\gamma w}\Bigr).
\end{equation*}
Indeed, $Rf=2\log n$ turns the middle term into $O(\log^2n/(\gamma w))$.
The first term is $O(\log^{-\eps/3}n\,\log\log n)$, because $R^2\log n/w<256\log^{-\eps/3}n$ and $\log w\le3\log\log n$, and this is $O(1/\eps)$, because $y\,2^{-\eps y/3}=O(1/\eps)$ for $y\ge0$.
The last term is at most the first.

For the signatures, let $K_0/K\ge8$.
Otherwise, widening puts the symbols into fields (\cref{lem:widen}), in less time than a round.
The strings are packed $w/(K_0\log n)$ to a word, $\sig$ is applied to the symbols of even and of odd index (\cref{lem:signature}), and \cref{lem:packing} moves the signatures together, in $O((K_0\log n/w)(1+\log w/\log(K_0/4K)))$ operations per string.
If $K_0=w/\log n$, then $K_0/K\ge8K_0/R>\frac12\log^{2\eps/3}n$, hence $\log(K_0/4K)=\Omega(\eps\log\log n)$.
Otherwise, $K_0\log n\le8w/R$.
Both give $O(1/\eps)$.
\end{proof}

\begin{theorem}[Sorting by replays]\label{thm:sortreplay}
If there is a replay of gain $\gamma$, then $n$ distinct integers of $w$ bits, where $w=\log^{1+\eps}n\le\log^3n$, can be sorted in expected time
\begin{equation*}
O\Bigl(n\Bigl(\frac1\eps+\frac{\log^2n}{\gamma w}\Bigr)\Bigr).
\end{equation*}
\end{theorem}
\begin{proof}
We apply \cref{lem:levels}, whose condition holds by our choice of $K$.
A call of \Code and the radix sort of its codes take the expected time of \cref{lem:cost}, and $\lcp_\kappa$ takes $O(1)$ time.
It remains to bound the strings that \Chk drops when the procedure runs on $O(n)$ strings.
These strings have $O(nR)$ symbols, and $\sig$ fails to be injective on them with probability $O((nR)^2\,2^{-4\log n})=O(R^2/n^2)$, at most $1/n$ by \cref{lem:signature}.
In that case all strings may be dropped.
Otherwise, a string is bad with probability $O(R\,2^{-f})$ by \cref{lem:bad}, and the dropped strings are at most twice the bad ones (cf.~\cref{sec:radix}).
Hence \Chk drops an expected fraction $O(1/n+R\,2^{-f})=O(1/\log n)$ of its strings.
The result follows.
\end{proof}

\begin{remark}[Space]\label{rem:space}
Besides the records of the replay, the procedure keeps $O(R\log n)$ bits per string.
If the replay records $O(f^2)$ bits per position and partition, the records take $O(Rf^2)=O(f\log n)$ bits per string, that is, $O(f\log n/w)=O(\log^{1-4\eps/3}n)$ words.
Then sorting takes $O(n)$ words of space for $\eps\ge3/4$.
The same holds in expectation if the replay records $O(f^2)$ bits per position and partition in expectation.
\end{remark}

%% file: benes.tex
\section{Replays with Bene\v{s} networks}\label{sec:benes}

This section gives the direct replay (\cref{def:replay}), a radix sort with one stable partition per digit, and proves \cref{thm:main}. Let $d$ be the largest power of two with $d\le\log w$; thus $d>(1/2)\log w$, $2^d\le w$, and $d$ divides $f$, because $d\le\log w\le f$.
We will use $d$-bit digits.

\subsection{Bene\v{s} networks}\label{sec:blocks}

The positions are cut into \emph{blocks} of $w^2$ consecutive positions, numbered from $0$ to $w^2-1$ inside a block.
A block is sorted by packed sorting (\cref{lem:packsort}), and a permutation of a block is applied by a Bene\v{s} network~\cite{Ben65}, with masks set by the looping algorithm~\cite{OT71,NS82,LPV81}.
Costs are counted per word of positions, that is, per $w$ positions.

\paragraph{Swaps.}
For $j<2\log w$, the positions $i$ and $i\oplus2^j$ form a \emph{pair for bit $j$}.
A \emph{mask} for bit $j$ is a packed array $\mu_j$ of one bit per position, equal at the two positions of every pair, 
and the \emph{swap} along bit $j$ exchanges the fields of a packed array at the pairs where $\mu_j$ is $1$. 
For $b$-bit fields, let $\tilde\mu_j$ be $\mu_j$ restricted to the positions $i$ with $i[j]=0$ and with every bit widened to $b$ bits.
If $2^jb<w$, a pair lies in one word $x$, and the swap is $e=(x\oplus(x\gg2^jb))\wedge\tilde\mu_j$, $x\gets x\oplus e\oplus(e\ll2^jb)$; otherwise it is the same field of two words $x$ and $y$, and the swap is $e=(x\oplus y)\wedge\tilde\mu_j$, $x\gets x\oplus e$, $y\gets y\oplus e$.
A swap takes $O(1)$ operations per word and is its own inverse, and widening a mask takes $O(b\log w)$ operations per word of positions (cf.~\Cref{lem:widen}).
The \emph{Bene\v{s} network} is the sequence of the $4\log w-1$ swaps along the bits $0,1,\dots,2\log w-1,\dots,1,0$.

\paragraph{Sorting a block.}
By \cref{lem:packsort}, a block is sorted by distinct keys of $b$ bits in $O((b+\log w)\log^2w)$ operations per word of positions.
A permutation $\psi$, stored as the array $\psi[i]=\psi(i)$, is applied to $X$ by sorting the pairs $(\psi[i],X[i])$, which are distinct, giving $\psi_*X$.
Moreover, $\psi^*X=(\psi^{-1})_*X$, with $\psi^{-1}=\psi_*[0,1,\dots]$.

Given this,
we show the following lemma on how to compute the masks for a Bene\v{s} network for completeness.

\begin{lemma}[Bene\v{s} masks~\cite{OT71,LPV81,NS82}]\label{lem:benes}
For every permutation $\psi$ of the positions of a block, there are masks with which the Bene\v{s} network moves the field at every position $i$ to $\psi(i)$.
If every position $i$ holds $\psi(i)$, the masks are computed in $O(\log^5w)$ operations per word of positions.
\end{lemma}
\begin{proof}
The masks of the two swaps along bit $j$ are set for $j=0,1,\dots,2\log w-2$ in turn.
Before step $j$, $\psi$ is the permutation that the swaps between these two must apply, and it keeps the bits below $j$, that is, $\psi(i)[j']=i[j']$ for all $j'<j$.
Step $j$ gives every position $i$ a colour $c[i]\in\{0,1\}$: the first swap moves $i$ to the position of its pair with bit $j$ equal to $c[i]$, and the last swap moves it to $\psi(i)$ from the position of the pair of $\psi(i)$ with bit $j$ equal to $c[i]$.
A mask must be equal at the two positions of a pair, hence the colouring is valid iff, for all $i$,
\begin{equation*}
c[i]\ne c[i\oplus2^j]\qquad\text{and}\qquad c[i]\ne c[\psi^{-1}(\psi(i)\oplus2^j)].
\end{equation*}
Each condition pairs every position with one other, hence together they form cycles of even length, and a colouring is valid iff it alternates along every cycle.
The map $\tau[i]=\psi^{-1}(\psi(i\oplus2^j)\oplus2^j)$ moves two steps along every cycle.
With
\begin{equation*}
e_0[i]=i,\qquad e_{\ell+1}[i]=\min\bigl(e_\ell[i],\,e_\ell[\tau^{2^\ell}[i]]\bigr),
\end{equation*}
$e_{2\log w-1}[i]$ is the least position at an even distance from $i$.
Therefore $c[i]=e_{2\log w-1}[i][j]$ is a valid colouring because it alternates: the positions of a cycle agree below bit $j$, hence its least position $i_0$ has $i_0[j]=0$, and the least position at an odd distance from $i_0$ is $i_0\oplus2^j$.

Between the two swaps, $i$ must go from $i$ with bit $j$ replaced by $c[i]$ to $\psi(i)$ with bit $j$ replaced by $c[i]$, a permutation that keeps the bits below $j+1$: the $\psi$ of step $j+1$.
After the last step, $\psi$ keeps all bits but the last, hence the middle swap has the mask $\iv{\psi(i)\ne i}$.
A step takes $O(\log w)$ doublings, each $O(1)$ sorts of a block with keys of $O(\log w)$ bits, hence the $O(\log w)$ steps take $O(\log^5w)$ operations per word of positions.
\end{proof}

\noindent With the masks widened to $b$ bits, a packed array with $b$-bit fields passes the network, forwards or backwards, in $O(\log w)$ operations per word.

\subsection{The replay}\label{sec:benesreplay}

Let every position hold a key of at most $\log w$ bits, and recall the stable partition by the keys (\cref{def:partition}).

\begin{lemma}[Stable partitions]\label{lem:partition}
For a given $b\le w$, the stable partition by keys of at most $\log w$ bits is recorded in $O(\log^5w+b\log^2w)$ operations per word of positions, and then a packed array with $b$-bit fields passes it, forwards or backwards, in $O(\log w)$ operations per word.
\end{lemma}

\begin{proof}
Pad the positions to an integer number of blocks (at most one more range), and let $F'$ mark the first positions of the ranges and of the blocks; every range of $F'$ lies inside a block.
The range copy (cf.~\cref{lem:rangecopy}) gives every position the first position of its range of $F'$.
A sort of every block by (first position of the range of $F'$, key, position), with at most $5\log w$ bits, gives the stable partition $\theta$ by $F'$, a second sort sends $\theta(i)$ back to every position $i$, and \cref{lem:benes} gives the masks of $\theta$, which are widened to $b$ bits.
All of this takes $O(\log^5w+b\log^2w)$ operations per word of positions.

After $\theta$, every range of $F'$ is sorted by key: it holds one \emph{run} of consecutive positions for every key that occurs in it.
A range of $F$ inside a block is a range of $F'$, and it is partitioned.
A range of $F$ across several blocks is cut by the blocks into sorted pieces.
Its stable partition is the concatenation of all runs of the range, ordered by key, and for equal keys by block.
Hence a run moves, as a whole, to the first position of the range, plus the number of positions of the range with a smaller key, plus the lengths of the runs of its key in earlier blocks.
These destinations are computed with one counter per key: a pass over the runs of the range counts the positions of every key, prefix sums give where every key begins, and a second pass, in the order of the blocks, gives every run its destination.
A block has $w$ words of positions and meets at most two ranges across blocks, with at most $2w$ runs, hence this takes $O(1)$ operations per word of positions.

Let $\sigma$ be this move of the runs. Then the stable partition is $\rho=\sigma\circ\theta$, where $\theta$ acts inside the blocks and $\sigma$ moves onto the new ranges.
A packed array passes $\theta$ by the swaps, and $\sigma$ by copying every run to its destination through a second array, a run in $O(1)$ operations plus $O(1)$ per word of its fields.
Backwards, these steps are undone in reverse order.
\end{proof}

\begin{theorem}[Bene\v{s} replay]\label{thm:replay}
The stable partitions by the digits of $d$ bits of the labels, least significant first, compose to the stable partition by the labels and form a replay of gain $\Omega(1)$.
\end{theorem}

\begin{proof}
The composition is a radix sort, least significant digit first: since every partition is stable, it sorts every range of $F$ stably by label.

The record is made while the label array $\Lambda$ passes it. After the partitions by the lower digits, \cref{lem:packing} moves the next digit of every label together, and the stable partition by it is recorded (\cref{lem:partition}, with $b=f$). A word of labels is $1/f$ word of positions, hence the $f/d$ digits take
\begin{equation*}
\frac fd\cdot O\Bigl(\log w+\frac{\log^5w+f\log^2w}f\Bigr)=O\Bigl(f+\frac{\log^5w}d+\frac{f\log^2w}d\Bigr)=O(\log n)
\end{equation*}
operations per word of labels, because $\log^4w\le\log n$ and $4\log w\le R$.
A packed array with $f$-bit fields passes the $f/d$ steps of a partition in $O((f/d)\log w)=O(f)$ operations per word (\cref{lem:partition}), because $d>(1/2)\log w$.
Hence it passes $t$ consecutive partitions in $O(tf)$ operations per word, which is the bound of \cref{def:replay} with $\gamma=\Omega(1)$.
Per position, a digit records $O(\log w)$ masks of $f$ bits, and the $f/d$ digits record $O(f^2)$ bits.
\end{proof}

\ThmCoding*

\begin{proof}
By \cref{sec:reductions}, the keys are distinct and $w=\log^{1+\eps}n\le\log^3n$, and $\eps\ge\frac34$ for large $n$, because $w=\Omega(\log^2n)$. The Bene\v{s} replay (\cref{thm:replay}) has gain $\Omega(1)$.
Therefore, \cref{thm:sortreplay} gives expected time $O(n(1/\eps+\log^2n/w))=O(n)$, in $O(n)$ words of space (\cref{rem:space}).
\end{proof}

\noindent A Bene\v{s} network only routes: a swap moves fields without combining them, and the replay pays one operation per word and label bit.
The replay of \cref{sec:algebra} pays less because it does not only route: between its two Walsh--Hadamard transforms, a word holds linear combinations of the rows of its batch.
This is the idea of network coding, which Li, Li and Liu~\cite{LLL26} use for faster external-memory integer sorting.

%% file: algebra.tex
\section{Replays with multiplication}\label{sec:algebra}

This section proves \cref{thm:algebra}.
The sort inside the blocks, which costs the Bene\v{s} replay one operation per word and label bit, becomes a sort of short chunks of rows of one word each, followed by a transpose across the rows.
The ranges are in random order, hence the chunks sort alike, and almost every row has a single tag, which allows it to move as one word.
\Cref{sec:rowsort} gives the replay from a \emph{row layout}, which keeps a row in a word with two operations on rows (\cref{thm:algreplay}). \Cref{sec:products} gives the techniques for products of words, and \cref{sec:represent} builds a row layout from them, with masks and indices that select one shift for every field (\cref{lem:permute,lem:rows}).
We assume that $w\le\log^2n$, that $\eps\ge\frac34$, and that $n$ is large (\cref{sec:reductions}).

\subsection{Transpose steps}\label{sec:rowsort}

\paragraph{Parameters.}
Let $s$ be the largest power of two with $s^5\le\log w$, let $m=s\log s$, hence $2^m=s^s$, and let $d$ be the largest power of two with $d\le m/4$. Thus $d=\Theta(s\log s)$ and $\log s=\Theta(\log\log w)$. For large $n$, $d\le\frac12\log w$ and $2^m=w^{o(1)}$, in particular $\log^6w\le2^m\le w/\log w$. Since $w\le\log^2n$, $f>\frac18\log^{2/3}n\ge\frac18w^{1/3}$, hence $d$ divides $f$ and $d\log w\le f$.

Recall that the positions are the places of the strings in the contiguous order, cut into ranges by $F$ (\cref{sec:table}), and that a block is a sequence of $w^2$ consecutive positions (\cref{sec:blocks}).
Let $g\ge0$ be an integer with $2^{m+g}\le w/f$ and $2^{m+g}=\Omega(w/f)$.
We cut every range into batches, rows, and chunks, by the offset of a position from the first position of its range.

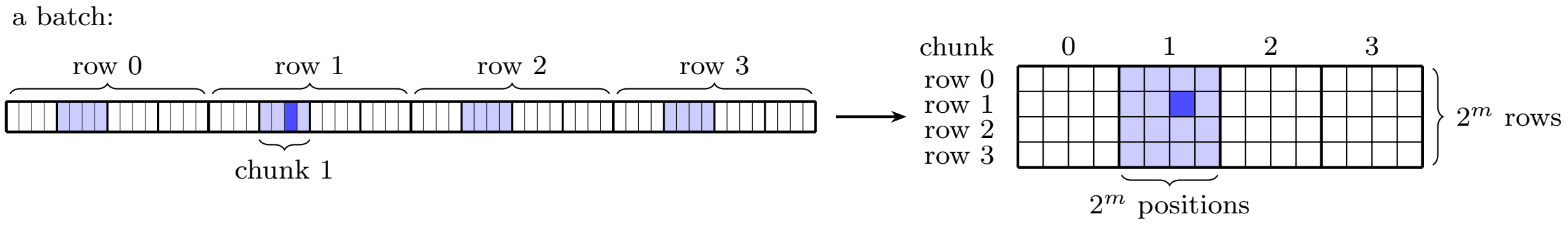
\begin{figure}[ht]
\centering
\begin{tikzpicture}[x=0.26cm,y=0.26cm,
  note/.style={font=\scriptsize},
  br/.style={decorate,decoration={brace,amplitude=3pt}},
  arr/.style={-{Stealth[length=1.6mm]},thick}]
\begin{scope}[shift={(0,-2.6)}]
\fill[blue!20] (2,0) rectangle (4,1.2) (10,0) rectangle (12,1.2) (18,0) rectangle (20,1.2) (26,0) rectangle (28,1.2);
\fill[blue!70] (11,0) rectangle (11.5,1.2);
\draw[very thin,xstep=0.5,ystep=1.2] (0,0) grid (32,1.2);
\draw[semithick,xstep=2,ystep=1.2] (0,0) grid (32,1.2);
\draw[thick,xstep=8,ystep=1.2] (0,0) grid (32,1.2);
\foreach \x in {0,1,2,3}
  \draw[br] (8*\x+0.15,1.5) -- (8*\x+7.85,1.5) node[midway,above=2pt,note] {row $\x$};
\draw[br] (12,-0.3) -- (10,-0.3) node[midway,below=2pt,note] {chunk $1$};
\node[note,anchor=west] at (-0.3,4.6) {a batch:};
\draw[arr] (32.8,0.6) -- (35.6,0.6);
\end{scope}
\fill[blue!20] (44,-4) rectangle (48,0);
\fill[blue!70] (46,-2) rectangle (47,-1);
\draw[step=1] (40,-4) grid (56,0);
\draw[thick,step=4] (40,-4) grid (56,0);
\node[note,anchor=east] at (39.6,0.8) {chunk};
\foreach \c in {0,1,2,3} {
  \node[note] at (42+4*\c,0.8) {$\c$};
  \node[note,anchor=east] at (39.6,-\c-0.5) {row $\c$};}
\draw[br] (56.4,-0.1) -- (56.4,-3.9) node[midway,right=3pt,note] {$2^m$ rows};
\draw[br] (47.9,-4.3) -- (44.1,-4.3) node[midway,below=2pt,note] {$2^m$ positions};
\end{tikzpicture}
\caption{A batch for $m=g=2$: its $2^{2m+g}=64$ consecutive positions in the range, and its layout, row below row. Chunk $q$ of its rows is a $2^m\times2^m$ matrix (shaded for $q=1$); the dark position, at offset $22$, is $(x,y,q)=(1,2,1)$.}
\label{fig:batch}
\end{figure}

\begin{definition}[Rows and batches]\label{def:rows}
A position at offset $j$ from the first position of its range is $(x,y,q)$, where
\begin{equation*}
j=\underbrace{\makebox[2.2em]{$\cdots$}}_{\text{batch}}\,\underbrace{\makebox[2.2em]{$x$}}_{m\text{ bits}}\,\underbrace{\makebox[2.2em]{$q$}}_{g\text{ bits}}\,\underbrace{\makebox[2.2em]{$y$}}_{m\text{ bits}}\,,\qquad
y=j\bmod2^m,\quad q=\lfloor j/2^m\rfloor\bmod2^g,\quad x=\lfloor j/2^{m+g}\rfloor\bmod2^m.
\end{equation*}
A \emph{chunk} is the $2^m$ positions with the same $\lfloor j/2^m\rfloor$, a \emph{row} the $2^{m+g}$ positions with the same $\lfloor j/2^{m+g}\rfloor$, and a \emph{batch} the $2^{2m+g}$ positions, of $2^m$ rows, with the same $\lfloor j/2^{2m+g}\rfloor$.
A row or a batch is \emph{complete} if its range holds all of its positions.
See~\Cref{fig:batch}.
\end{definition}

\noindent Thus a row has $2^g$ chunks, and by the choice of $g$ a word holds the labels of a row.
A batch is laid out as $2^m$ rows of $2^g$ chunks, and chunk $q$ of its rows is a $2^m\times2^m$ matrix (\cref{sec:words}).
The \emph{shear} of a batch moves $(x,y,q)$ to $(x\oplus y,y,q)$.

\begin{definition}[Row layout]\label{def:rowlayout}
A \emph{row layout} keeps every row of labels in one word such that the chunks of a row are permuted, by any given permutations of $[2^m]$, one for every chunk of the row, and a batch is sheared, in $O(s)$ operations per row, plus $\log^{O(1)}w$ operations per row that pre-compute values from the permutations. Moreover, a row is converted to or from a packed array in $O(\log w)$ operations, and the fixed words take time $n^{o(1)}$.
\end{definition}

Let every position hold a \emph{tag} in $[2^d]$.
A permutation $\theta$ of the positions sorts every chunk of a batch by tag and transposes each of its matrices, such that row $\nu$ of the batch receives position $\nu$ of every sorted chunk (recall \cref{fig:replay}b).
Every chunk is a uniform sample of its range, hence the sorted chunks agree position by position, except near the places where the tag changes, and almost every row has one tag.

Precisely, let $\nu_{x,q}$ be the stable partition by tag of chunk $q$ of row $x$: it moves the position $y$ of the chunk to $\nu_{x,q}(y)$, the number of positions $y'$ of the chunk with a smaller key $(\text{tag},y')$. On every complete batch inside a block, $\theta$ permutes chunk $q$ of row $x$ by $y\mapsto\nu_{x,q}(y)\oplus x$, a permutation of $[2^m]$ of its own for every row and chunk, and then shears,
\begin{equation*}
(x,y,q)\ \mapsto\ (x,\nu_{x,q}(y)\oplus x,q)\ \mapsto\ (\nu_{x,q}(y),\nu_{x,q}(y)\oplus x,q),
\end{equation*}
and elsewhere $\theta$ is the identity.
Thus, $\theta$ sends $(x,y,q)$ to the row $\nu_{x,q}(y)$: row $\nu$ of the batch receives position $\nu$ of every sorted chunk.
Moreover, only this row matters: the place $\nu_{x,q}(y)\oplus x$ in it makes $\theta$ a permutation of every chunk followed by the shear, the two operations of a row layout.
After $\theta$, a row of a complete batch inside a block is a \emph{single-tag row} if its positions have one tag.
A position is \emph{single-tag} if it lies in a single-tag row.

\begin{definition}[Transpose step]\label{def:record}
The \emph{transpose step} of a range by the tags is $\rho=\sigma\circ\theta$, where $\sigma$ is the stable partition of the range by the key $(\text{tag},\iv{\text{not single-tag}})$.
\end{definition}

\noindent As in \cref{lem:partition}, $\theta$ acts inside the blocks and $\sigma$ moves onto the new ranges. After $\theta$, every batch has its rows in the order of their tags, hence the rows of one tag are spread over the batches of the range, with the rows that are not single-tag between them.
The new ranges take the place of the old range, one for every tag, in the order of the tags, and $\sigma$ gathers on the new range of a tag first its single-tag rows, then its other positions.
Thus, a single-tag row goes, as one word, to the first position of its new range plus $2^{m+g}$ positions for every earlier single-tag row of its tag, and the other positions follow one by one.
A new range is cut into rows from its first position, hence a single-tag row lands on a row of a new range.

A label has $f/d$ digits of $d$ bits.
The labels partition a range in $f/d$ rounds, one for every digit, from the most significant.
Round $i$ applies the transpose step by digit $i$ to every range across blocks, which replaces it by new ranges, one for every value of the digit.
A range inside a block is left as it is.
After the last round, one sort of every block sorts every range inside it stably by label.

\begin{definition}[Partition by transpose steps]\label{def:tpartition}
The \emph{partition by transpose steps} by labels $\Lambda$ is the composition of these $f/d$ rounds and the sorts inside the blocks.
\end{definition}

\noindent After the last round, the labels of a range across blocks are equal, because every digit was used on it, and a range inside a block is sorted by label.
Hence the positions of every label are contiguous.
Every step is determined by $F$ and the digits used so far, hence this is a partition by the labels (\cref{def:partition}).

The most significant digit comes first because a transpose step is not stable, hence a later step must act inside the new ranges of the earlier ones.
A transpose step also needs its range in random order.
If the labels are fixed functions of the strings and the ranges are in random order, then the new ranges of every step are in random order, because a step is a partition by its digit (\cref{lem:random}).

Next, we show the following central lemma that allows us to handle non single-tag rows differently.
Its proof uses Hoeffding's inequality~\cite{Hoe63}, which also holds for samples without replacement.

\begin{lemma}[Most rows are single-tag]\label{lem:remainder}
Let the tags be fixed functions of the strings, and let the ranges be in random order. Then the positions of the ranges across blocks that are not single-tag after $\theta$ are an expected fraction $O(1/\log w)$ of all positions.
\end{lemma}

\begin{proof}
Fix a complete batch inside a block.
After $\theta$, its row $\nu\in[2^m]$ holds position $\nu$ of every sorted chunk.
For a tag $\tau$ and a chunk, let $n_\tau$ be the number of positions of the chunk with tag at most $\tau$.
Position $\nu$ of the sorted chunk has tag at most $\tau$ iff $\nu<n_\tau$, hence row $\nu$ is not single-tag only if $\min n_\tau\le\nu<\max n_\tau$ for some $\tau$, over the chunks of the batch.
A chunk is a uniform sample, without replacement, of $2^m$ strings of its range.
Hence, by Hoeffding's inequality, $n_\tau$ is within $2\sqrt{2^m\log w}$ of its mean, the same for all chunks,
except with probability $2w^{-8}$, for each of the at most $w^2$ chunks.
Thus,
\begin{equation*}
\E[\text{rows that are not single-tag}]\le\sum_\tau\E[\max n_\tau-\min n_\tau]\le2^d\bigl(4\sqrt{2^m\log w}+1\bigr)\le\frac{5\cdot2^m}{\log w},
\end{equation*}
because $2^d\le2^{m/4}$ and $\log^6w\le2^m$. The other positions that are not single-tag lie in batches that are incomplete or meet two blocks. Each end of a block is crossed by at most one range, and thus, a block meets at most four such batches of ranges across blocks, with at most $4\cdot2^mw\le4w^2/\log w$ of its positions.
The result follows.
\end{proof}

\begin{theorem}[Replay with multiplication]\label{thm:algreplay}
With a row layout, the partitions by transpose steps form a replay of gain $\Omega(d/s)$.
\end{theorem}

\begin{proof}
All costs are per word of labels.
A word holds $w/f$ labels, and a row has $\Theta(w/f)$ positions, hence a word of labels holds $O(1)$ rows.
A label array is kept in two parts.
The first has one word for every row that lies in a complete batch inside a block, in a range across blocks, and this word stores the row in the row layout.
The second is a packed array of the labels at all other positions.

To record a step, the range copy gives every position the first position of its range, and a sort of every block by (batch, row, chunk, tag, position) gives the stable partitions $\nu_{x,q}$, the single-tag rows, and, for every tag, the numbers of positions and of single-tag rows of the block.
A block meets at most two ranges across blocks, and prefix sums of these numbers over the blocks of every such range, with $2^d\le w$ counters per block, give the first position of every new range, and the destination of every single-tag row: the first position of the new range of its tag, plus $2^{m+g}$ for every earlier single-tag row of its tag.
The positions that are not single-tag are gathered, in their order, into one packed array, whose stable partition by tag is recorded by \cref{lem:partition}, with keys of $d\le\log w$ bits.
On the new range of a tag, the positions of that tag in this array follow the single-tag rows, as one run.
The record holds the pre-computed values of the row layout, for the permutations of $\theta$ and for their inverses, the destinations of the single-tag rows and of the runs, and the record of \cref{lem:partition}.
The tags are digits of the labels, which pass the steps meanwhile, and the sorts of the ranges inside blocks are recorded by two sorts and \cref{lem:benes}.
Hence, a partition is recorded in $(f/d)\,f\log^{O(1)}w$ operations per word of positions, that is, $(f/d)\log^{O(1)}w=O((s/d)\log n)$ per word of labels, because $\log n/f=R/2\ge\log^{1/4}n\ge\log^{O(1)}w$.

Forwards, through $\theta$, a row takes $O(s)$ operations.
Through $\sigma$, a single-tag row moves as one word to its destination. The other rows of complete batches inside blocks are converted to packed arrays, the positions that are not single-tag are gathered, partitioned by the record of \cref{lem:partition}, and copied, run by run, onto the new ranges, and the rows of the new ranges that hold such positions and lie in complete batches inside blocks are converted back to words.
Backwards, these steps are undone in reverse order; through $\theta$, the shear is its own inverse, and the chunks are permuted by the inverse permutations.
A row is converted, either way, in $O(\log w)$ operations only if it holds positions that are not single-tag, before or after the step, or lies in a batch that is incomplete or meets two blocks.
A step moves the positions that are not single-tag without changing their number, a new range of a range across blocks holds them in consecutive rows from the end of its single-tag rows, and a block meets at most two ranges across blocks.
Hence, by \cref{lem:remainder} and its proof, these rows are an expected fraction $O(1/\log w)$ of all rows, and the conversions, the gather and \cref{lem:partition} take $O(1)$ expected operations per row.
Thus, the $tf/d$ steps of $t$ consecutive partitions cost $O(tfs/d)$ expected operations per word.
The new ranges of a range inside a block all lie inside the block, hence a row is converted once per partition for the sorts inside the blocks, which cost $O(t\log w)=O(tfs/d)$ (\cref{lem:benes}), because $f\ge d\log w$.
Therefore, the gain is $\Omega(d/s)$.

Per position, a step records $O(f)$ bits for the $O(1)$ words of every row, and $O(f\log w)$ bits for every position that is not single-tag, and the sorts inside the blocks record $O(f\log w)$ bits. Therefore, a partition records $O(f^2/d+f\log w)=O(f^2)$ bits per position in expectation.
\end{proof}

\subsection{Products of words}\label{sec:products}

This subsection gives two techniques for computing with products of words, in general form. A word is read as several residues that multiply separately, and a Walsh--Hadamard transform across words moves every field to another word. Throughout, $p$ is an odd prime, $M\ge2$ and $N$ are powers of two such that $2M$ divides $p-1$, $\omega\in\mathbb{Z}_p$ has order $2M$, and a word has $MN$ fields of $\ell$ bits, where $MNp^2\le2^\ell$.

\paragraph{Fields modulo $p$.}
For words $W$ and $W'$ whose fields hold numbers modulo $p$, the following take $O(1)$ operations: reducing the fields modulo $p$, computing a linear combination of the two words over $\mathbb{Z}_p$, and computing their \emph{cyclic convolution}, i.e., the word whose field $j$ is $\sum_{i\in[MN]}\bitf{W}{i}{\ell}\,\bitf{W'}{(j-i)\bmod MN}{\ell}$ modulo $p$. 
Indeed, $0\le x-p\lfloor x\lfloor2^\ell/p\rfloor/2^\ell\rfloor<2p$ for $x<2^\ell$; two multiplications by $\lfloor2^\ell/p\rfloor$, for the fields of even and of odd index, give the quotient in every field, and a multiplication by $p$ and a subtraction leave every field below $2p$.
Adding $2^{\ell-1}-p$ to every field sets its top bit iff it is at least $p$, because $p\le2^{\ell-1}$, and subtracting $p$ times these bits completes the reduction.
The fields of a linear combination are below $2p^2$. The integer product of $W$ and $W'$ has $2MN$ fields, sums of at most $MN$ products below $p^2$, hence below $2^\ell$, with no carries between fields, and one shift and one addition fold its upper half onto its lower half, which is the reduction modulo $2^w-1$.

\paragraph{Words as polynomials.}
A word $W$ is read as the polynomial $W(z)=\sum_{j\in[MN]}\bitf{W}{j}{\ell}\,z^j$ over $\mathbb{Z}_p$, that is, $W=W(2^\ell)$: the coefficients are packed into an integer, as in the multiplication of polynomials by integers~\cite{Sch82}. Polynomials are only a notation for shifts: field $j$ of $W$ is the coefficient of $z^j$, $z^aW(z)$ is $W$ shifted by $a$ fields, the product $C(z)W(z)$ with a word $C$ of ones in the fields of a set is the sum of the shifts of $W$ by the elements of the set, and a mask keeps the coefficients of a set of exponents. The cyclic convolution of two words is their product modulo $z^{MN}-1$, where shifts are cyclic.

\begin{definition}[Residues]\label{def:residues}
The \emph{residues} of a word $W$ are the arrays $W^{(r)}$ of $N$ numbers modulo $p$, for $r\in[M]$, with $W^{(r)}(z)=W(z)\bmod(z^N-\omega^{2r})$. An \emph{index} is a number $e\in[N]$, and the \emph{mask} of a set of indices is the word with all ones in the fields $jN+e$, for all $j\in[M]$ and all $e$ in the set, and zeros elsewhere.
\end{definition}

\noindent Since $z^{jN}\equiv\omega^{2rj}$, the residues are $W^{(r)}[e]=\sum_{j\in[M]}\omega^{2rj}\,\bitf{W}{jN+e}{\ell}$. Modulo $z^N-\omega^{2r}$, a term $\omega^{-2r}z^{N-a}$ is $z^{-a}$, and the product of a residue with $z^a$, for an integer $a$, shifts its field $e$ to the index $e+a$, if every nonzero field stays in $[N]$.
We can encode and decode in this form in $O(\log w)$ operations, using Bluestein's trick~\cite{Blu70}.

\begin{lemma}[Residues]\label{lem:residues}
Every $M$ arrays of $N$ numbers modulo $p$ are the residues of exactly one word. Sums and products of words are those of their residues, and a mask clears the fields outside its set in every residue. A word $W$ converts to and from the word with $W^{(r)}[e]$ in field $rN+e$ in $O(\log w)$ operations.
\end{lemma}

\begin{proof}
Words are multiplied modulo $z^{MN}-1$, and $z^N-\omega^{2r}$ divides $z^{MN}-1$, because $\omega^{2rM}=1$. Hence reduction modulo $z^N-\omega^{2r}$ respects sums and products. In every field $e$, the residues are the Fourier transform of length $M$ of the fields $jN+e$, which is inverted by $\bitf{W}{jN+e}{\ell}=M^{-1}\sum_r\omega^{-2rj}W^{(r)}[e]$, because $\omega^2$ has order $M$.
A mask treats the fields $jN+e$, $j\in[M]$, alike. For the conversion, since $2rj=r^2+j^2-(r-j)^2$, and $\omega^{j^2}$ depends only on $j\bmod M$, because $M$ is even, Bluestein's identity
\begin{equation*}
W^{(r)}[e]=\omega^{r^2}\sum_{j\in[M]}\omega^{-(r-j)^2}\,\omega^{j^2}\bitf{W}{jN+e}{\ell}
\end{equation*}
turns the transform into one product with the fixed word $\sum_j\omega^{-j^2}z^{jN}$, between two fieldwise products, by $\omega^{j^2}$ in the fields $jN+e$ (and by $\omega^{r^2}$ in the fields $rN+e$). A fieldwise product takes $O(\log M)$ operations: for every bit $i$ of $j^2\bmod2M$, a fixed mask selects the fields $jN+e$ for which $j^2\bmod2M$ has bit $i$ set, which are multiplied by $\omega^{2^i}$ and reduced. The inverse uses $\omega^{-1}$, $M^{-1}$.
\end{proof}

\paragraph{Shearing.}
In the shear of a batch, the fields of a position $(x,y,q)$ move from word $x$ to word $x\oplus y$.
A word does not know its positions, only its indices.
Hence fix a number $y_e\in[2^m]$ for every index $e\in[N]$: the field at index $e$ of word $x$ must move to word $x\oplus y_e$.
For words $W=(W_x)_{x\in[2^m]}$, the \emph{Walsh--Hadamard transform} $\mathcal H$ (\cref{sec:results}) and the \emph{sign change} $\mathcal S$ are
\begin{equation*}
\mathcal H(W)_{\hat x}=\sum_x(-1)^{\langle\hat x,x\rangle}W_x,\qquad\mathcal S(W)_{\hat x}=\bigl(W_{\hat x}\wedge\neg\eta_{\hat x}\bigr)+\bigl((p\cdot1_\ell-W_{\hat x})\wedge\eta_{\hat x}\bigr),
\end{equation*}
where $\langle\cdot,\cdot\rangle$ is the inner product of bits modulo $2$, and $\eta_{\hat x}$ is the mask of the indices $e$ with $\langle\hat x,y_e\rangle=1$.
The fields of $W_{\hat x}$ are reduced modulo $p$, hence $\mathcal S$ replaces a field $v$ by $p-v$ at the indices of $\eta_{\hat x}$, with no borrows between fields, and keeps the other fields.

\begin{lemma}[Shearing by transforms]\label{lem:shear}
Let $W'=2^{-m}\cdot\mathcal H(\mathcal S(\mathcal H(W)))$, where $2^{-m}$ is the inverse modulo $p$.
Then $(W'_x)^{(r)}[e]=W_{x\oplus y_e}^{(r)}[e]$ for every word $x$, every residue $r$, and every index $e$.
\end{lemma}

\begin{proof}
The three maps act on every index of every residue separately (\cref{lem:residues}).
Fix $r$ and $e$, and let $y=y_e$ and $A_x=W_x^{(r)}[e]$.
Then $\mathcal H$ gives $\sum_x(-1)^{\langle\hat x,x\rangle}A_x$ in word $\hat x$, $\mathcal S$ multiplies it by $(-1)^{\langle\hat x,y\rangle}$, and $\mathcal H$ gives, in word $x'$,
\begin{equation*}
\sum_{\hat x}(-1)^{\langle\hat x,x'\rangle}\sum_x(-1)^{\langle\hat x,x\oplus y\rangle}A_x=2^mA_{x'\oplus y}.\qedhere
\end{equation*}
\end{proof}

\subsection{The row layout}\label{sec:represent}

\paragraph{Parameters.}
\Cref{tab:params} fixes the parameters of \cref{sec:products}, which is used only with these values.
Thus a row has $2^g=MG$ chunks: a residue holds $G$ of them, numbered $c\in[G]$, and chunk $c$ of residue $r$ is chunk $q=rG+c$ of the row.
A label is cut into $L$ fields of $f/L$ bits.

\begin{table}[ht]
\centering
\small
\begin{tabular}{@{}lll@{}}
\toprule
parameter & value & role\\
\midrule
$N$ & $2^{128s^3\log s}$ & indices\\
$G$ & $(4s)^s/8$ & chunks per residue\\
$L$ & $N/(16(2s)^{2s})$ & fields per label\\
$p$ & least prime with $p\equiv1\pmod{2^{f/L}}$ & modulus\\
$\ell$ & least power of two with $2^\ell\ge p^3$ & bits per field of a word\\
$M$ & $w/(N\ell)$ & residues per word\\
$\omega$ & an element of order $2M$ of $\mathbb Z_p$ & root of unity\\
$g$ & $\log(MG)$ & $2^g$ chunks per row\\
\bottomrule
\end{tabular}
\caption{The parameters of the row layout, in the order in which they are fixed. The parameters $s$, $m$ and $d$ are those of \cref{sec:rowsort}.}
\label{tab:params}
\end{table}

Since $s^5\le\log w$, $N=w^{o(1)}$, hence $f/L=16f(2s)^{2s}/N$ is a power of two with $\log w\le f/L=o(\log n)$.
By Linnik's theorem~\cite{Lin44}, $\log p=O(f/L)$, hence $3f/L<\ell=O(f/L)$ and $f<L\ell=O(f)$. Since $N\ell=O(f(2s)^{2s})$, $M\ge2$ is a power of two. Since $2M\le w\le2^{f/L}<p$, $2M$ divides $p-1$, hence $\omega$ exists, and $MNp^2<p^3\le2^\ell$. A row has $2^{m+g}=MG\,2^m=w/(128L\ell)$ positions, at most $w/f$ and $\Omega(w/f)$. Already for $s=2$, an index has $128s^3\log s=1024$ bits, and $M\ge2$ needs $w>2^{1024}$: the construction is asymptotic only.

\paragraph{Indices.}
An index $e\in[N]$ is read as a packed array of $16s^3$ fields of $8\log s$ bits, and as a matrix with $s$ rows of $16s^2$ fields (cf.~\cref{sec:words}).
As in packed sorting~\cite{AHNR98}, every field has a guard that absorbs overflows: a field of value $v$ holds the \emph{number} $v\bmod4s^2$ below the \emph{guard} $\lfloor v/4s^2\rfloor$, and $e[i,j]$ is the number of the field $16s^2i+j$ of $e$.
The index is \emph{guarded} if no guard is $0$ or $s^6/4-1$.
An integer matrix $a$ with entries $|a[i,j]|<4s^2$ stands for the integer $\sum_{i,j}a[i,j]\,s^{8(16s^2i+j)}$.
Adding it to a guarded index $e$ changes every field by less than $4s^2$, hence no field overflows, and $e+a$ is an index with the numbers $(e[i,j]+a[i,j])\bmod4s^2$.

\paragraph{Signs.}
Write a number $u\in[4s^2]$ in base $2s$, as $u=u_0+2s\,u_1$ with $u_0,u_1\in[2s]$.
Its \emph{sign} is $\sgn(u)=\iv{u_0\ge s,\ u_1=0}-\iv{u_0=0,\ u_1\ge s}$.
A digit $y\in[s]$ has two forms, a number of sign $1$ and a number of sign $-1$,
\begin{equation*}
y^+=s+y\qquad\text{and}\qquad y^-=2s(s+y).
\end{equation*}

\begin{lemma}[Signs]\label{lem:digits}
For all digits $y,u,v\in[s]$,
$\sgn\bigl(y^\pm-u^\pm+v^\mp\bigr)=\mp\,\iv{y=u}$,
with addition modulo $4s^2$.
\end{lemma}

\begin{proof}
In base $2s$, the number $y^+-u^++v^-=y-u+2s(s+v)$ has the digits $(y-u,\,s+v)$ if $y\ge u$, and $(2s+y-u,\,s+v-1)$ otherwise, where both digits are not zero. The number $y^--u^-+v^+=2s(y-u)+s+v$ has the digits $(s+v,\,(y-u)\bmod2s)$.
\end{proof}

\paragraph{Masked products.}
A product applies every shift of one word to every index of the other, and masks before and after it keep some of the shifts. Let the \emph{class} of an index $e$ be $\operatorname{class}(e)=\sum_{i,j}\sgn(e[i,j])\bmod4s$, and let $\mu_h$ be the mask of the indices of class $h$, for $h\in[4s]$.

\begin{definition}[Masked product]\label{def:masked}
For words $C$ and $W$, with the subscripts modulo $4s$,
\begin{equation*}
C\triangleright W=\sum_{h\in[4s]}\bigl(C\cdot(W\wedge\mu_h)\bigr)\wedge\mu_{h+2s},
\end{equation*}
which takes $4s$ products. On monomials with $e,e+a\in[N]$, extended bilinearly to polynomials,
\begin{equation*}
z^{a}\triangleright z^e=\iv{\operatorname{class}(e+a)\equiv\operatorname{class}(e)+2s}\;z^{e+a},
\end{equation*}
with the congruence modulo $4s$: the shift $a$ is kept at $e$ iff it raises the class by $2s$.
\end{definition}

\noindent Masks and products are linear on residues (\cref{lem:residues}): the first mask keeps the fields of $W^{(r)}$ at the indices $e$ of class $h$, a term $z^a$ of $C^{(r)}$ shifts them to $e+a$, and the second mask keeps those of class $h+2s$. Hence, if $e+a\in[N]$ for all terms $z^a$ of $C^{(r)}$ and $z^e$ of $W^{(r)}$, for all $r$, then
\begin{equation}\label{eq:bilinear}
(C\triangleright W)^{(r)}=C^{(r)}\triangleright W^{(r)}\qquad\text{for }r\in[M].
\end{equation}
If a shift changes only $s$ entries of an index, each sign changes by at most $2$, hence the masked product keeps the shift iff it turns all $s$ entries from one nonzero sign into the other.

\paragraph{The goal.}
We look for indices $E^+[c,y,k]$ and $E^-[c,y,k]$ in $[N]$, and for integers $D^+[c,u,v]$ and $D^-[c,u,v]$ of absolute value below $N$, the \emph{shifts}, where $c\in[G]$, $y,u,v\in[2^m]$ and $k\in[L]$. The index $E^+[c,y,k]$ will hold field $k$ of the label at position $y$ of chunk $c$ of a residue. The masked product must keep, at every index, exactly the shift meant for it: $D^\pm[c,u,v]$ must carry $E^\pm[c,u,k]$ to $E^\mp[c,v,k]$, for every $k$, and must be rejected at all other indices. Equationally,
\begin{equation}\label{eq:select}
z^{D^\pm[c',u,v]}\triangleright z^{E^\pm[c,y,k]}=\iv{(c',u)=(c,y)}\,z^{E^\mp[c,v,k]}.
\end{equation}
Then $D^+[c,u,v]$ moves position $u$ of a chunk to $v$, and $D^-[c,v,v]$ brings the index back to its first form. For this, the indices of each table must be distinct, and all $E^\pm[c,y,k]+D^\pm[c',u,v]$ must lie in $[N]$.

\paragraph{The tables.}
Fix $s$ elements of the field $\GF(16s^2)$ and fix $G$ of the $(16s^2)^{s/2}=(4s)^s$ polynomials of degree less than $s/2$ over it, denoted $P_c$ for $c\in[G]$.
Let $P_c(i)\in[16s^2]$ be the number of the value of $P_c$ at the $i$-th point.
Their values at the $s$ points form a Reed--Solomon code~\cite{RS60}: two distinct polynomials of degree less than $s/2$ agree at fewer than $s/2$ points, and, by interpolation, at most $(16s^2)^{s/2-\alpha}$ of them take given values at $\alpha\le s/2$ given points.

The \emph{entries of $c$} are the entries $[i,P_c(i)]$, for $i\in[s]$.
Chunk $c$ of a residue keeps its positions there: for a position $y\in[2^m]$ with the digits $y_i=\bitf{y}{i}{\log s}$, let $Y^\pm[c,y]$ be the integer matrix with $y_i^\pm$ at $[i,P_c(i)]$, for $i\in[s]$, and zeros elsewhere. With a single polynomial, the indices with the entries of $Y^\pm[c,y]$, and any numbers elsewhere, already meet the goal, by \cref{lem:digits}. But only a fraction $(4s)^{-s}$ of the indices have entries of sign $1$ there, and a row would fill only this fraction of its word.
Hence, $G$ chunks share the indices, and a shift of $c'$ must be rejected at the indices of every $c\ne c'$.
Fewer than half of the entries of $c'$ are entries of $c$, and it suffices that the others never all have one sign.

\begin{definition}[Selectors]\label{def:base}
A \emph{selector} of $c\in[G]$ is a guarded index with zeros at the entries of $c$, such that, for every $c'\ne c$, its entries of $c'$ that are not entries of $c$ do not all have the same nonzero sign.
\end{definition}

\begin{lemma}[Density]\label{lem:other}
Every $c\in[G]$ has at least $L$ selectors.
\end{lemma}

\begin{proof}
A uniform index $\beta$ has zeros at the entries of $c$ with probability $(4s^2)^{-s}$.
A guard is $0$ or $s^6/4-1$ with probability $8s^{-6}$, whatever the number, hence $\beta$ is guarded with probability $(1-8s^{-6})^{16s^3}\ge1-128s^{-3}>1/2$, independently of its numbers, taking $s\ge8$ (which holds for large $n$).
Its other entries are uniform and independent of those of $c$, and such an entry has sign $1$ with probability $1/(4s)$, and sign $-1$ likewise. Let $P_{c'}$ agree with $P_c$ at $\alpha$ points. The $s-\alpha$ entries of $c'$ that are not entries of $c$ all have sign $1$ with probability $(4s)^{-(s-\alpha)}$. Counting the polynomials $P_{c'}$ by the sets of $\alpha$ points at which they agree with $P_c$, this holds for some $c'\ne c$ with probability at most
${G}/{(4s)^s}+\sum_{1\le\alpha<s/2}\binom s\alpha(4s)^{-\alpha}<1/8+(1+1/{4s})^s-1<7/{16}$,
and likewise for sign $-1$.
Hence, with probability more than $1-2\cdot7/16=1/8$, no $c'\ne c$ has all of these entries of the same nonzero sign.
The three events concern the numbers at the entries of $c$, the guards, and the numbers at the other entries, hence they are independent.
And therefore, $\beta$ is a selector with probability more than $(4s^2)^{-s}\cdot(1/2)\cdot(1/8)=L/N$.
\end{proof}

\noindent Let $\beta_c[k]$ be the $k$-th smallest selector of $c$, for $k\in[L]$, and let
\begin{equation*}
E^\pm[c,y,k]=\beta_c[k]+Y^\pm[c,y],\qquad D^\pm[c,u,v]=Y^\mp[c,v]-Y^\pm[c,u].
\end{equation*}
Thus a shift is a difference of two indices, $D^\pm[c,u,v]=E^\mp[c,v,k]-E^\pm[c,u,k]$ for every $k$.

\paragraph{Rows.}
Since $p>2^{f/L}$, a field of a label is a number modulo $p$. A word $W_x$ \emph{stores} row $x$, with the labels $\Lambda$, in the table $E^\pm$ if, for all $r\in[M]$, $c\in[G]$, $y\in[2^m]$ and $k\in[L]$,
\begin{equation*}
W_x^{(r)}\bigl[E^\pm[c,y,k]\bigr]=\bitf{\Lambda[(x,y,rG+c)]}{k}{f/L},
\end{equation*}
and $W_x^{(r)}[e]=0$ at every other index $e$. A row is kept in a word that stores it in $E^+$. For permutations $\psi_q$ of $[2^m]$, one for every chunk $q$ of a row, the \emph{multipliers} $C_\psi^+$ and $C_\psi^-$ are the words with the residues
\begin{equation*}
(C_\psi^\pm)^{(r)}(z)=\sum_{c\in[G]}\sum_{u\in[2^m]}z^{D^\pm[c,u,\psi_{rG+c}(u)]},
\end{equation*}
and $C_\iota^\pm$ are those of the identity permutations $\iota$.

\begin{lemma}[Permuting by products]\label{lem:permute}
If $W_x$ stores row $x$ in $E^+$, then $C_\iota^-\triangleright(C_\psi^+\triangleright W_x)$ stores in $E^+$ the row with every position $(x,y,q)$ moved to $(x,\psi_q(y),q)$.
The tables are fixed, and a search over the indices computes them in time $N^{O(1)}=n^{o(1)}$.
\end{lemma}

\begin{proof}
We first show that the masks and the tables meet the goal. A selector has zeros at the entries of $c$, hence $E^\pm[c,y,k]$ is guarded, with the entries $y_i^\pm$ of $c$.
A shift is an integer matrix with entries of absolute value below $4s^2$.
Hence, adding $D^\pm[c',u,v]$ to these indices gives an index in $[N]$, and adds entry by entry.

The shift $D^\pm[c',u,v]$ changes only the $s$ entries of $c'$, hence the masks keep it at an index iff it turns all of them from one nonzero sign into the other.
At $E^\pm[c,y,k]$ with $c'\ne c$, it does not: the entries of $c'$ that are not entries of $c$ are those of $\beta_c[k]$, and they do not all have the same nonzero sign.
For $c'=c$, the entries $y_i^\pm$ become $y_i^\pm-u_i^\pm+v_i^\mp$, which all have the sign $\mp1$ iff $u=y$ by \cref{lem:digits}.
The index is then $\beta_c[k]+Y^\mp[c,v]=E^\mp[c,v,k]$; this is \eqref{eq:select}.
The indices of each table are distinct, because $e=E^\pm[c,y,k]$ determines $(c,y,k)$.
First, $c$ is the only polynomial all of whose entries in $e$ have the sign $\pm1$: for $c'\ne c$, the entries of $c'$ that are not entries of $c$ are those of the selector $\beta_c[k]$.
Then, the entries of $c$ give the digits of $y$, and $e-Y^\pm[c,y]=\beta_c[k]$ yields $k$.
The field, the selectors, the tables and the masks are found by testing every index against every $c\in[G]$, in time $N^{O(1)}$.

Now, let $W_x$ store row $x$ in $E^+$.
The exponents stay in $[N]$, and thus \eqref{eq:bilinear} applies to both products.
By \eqref{eq:select}, a term $z^{E^+[c,y,k]}$ of $W_x^{(r)}$ survives one term of each product: with $v=\psi_{rG+c}(y)$,
\begin{equation*}
(C_\psi^+)^{(r)}\triangleright z^{E^+[c,y,k]}=z^{E^-[c,v,k]},\qquad(C_\iota^-)^{(r)}\triangleright z^{E^-[c,v,k]}=z^{E^+[c,v,k]}.
\end{equation*}
Hence the field at $E^+[c,y,k]$ moves to $E^+[c,\psi_{rG+c}(y),k]$, and these indices are distinct.
\end{proof}

\begin{lemma}[Row layout]\label{lem:rows}
Given the Walsh--Hadamard primitive, the words that store the rows in $E^+$ form a row layout.
\end{lemma}

\begin{proof}
A row has $2^{m+g}\le w/f$ positions, with $2^{m+g}=\Omega(w/f)$. A permutation of the chunks of a row takes two masked products (\cref{lem:permute}), which are $O(s)$ products and masks. For the shear, let $y_e=y$ for the index $e=E^+[c,y,k]$, and $y_e=0$ for every other index. By \cref{lem:shear}, two transforms and one mask per row give words that hold, at the index $E^+[c,y,k]$ of residue $r$ of word $x$, the field of the position $(x\oplus y,y,rG+c)$, and zeros at the other indices: they store the rows of the shear. The circuit of the primitive runs on words, a gate in $O(1)$ operations, hence a transform takes $O(m/\log m)=O(s)$ operations per row.

The values pre-computed from the permutations are the multipliers $C_\psi^+$. Every $D^+[c,u,v]$ is positive, because its entries $v_i^--u_i^+=2s(s+v_i)-s-u_i$ are, and every $D^-[c,u,v]$ is negative.
Hence, $(C_\psi^+)^{(r)}$ has a one in the field $D^+[c,u,\psi_{rG+c}(u)]$ for every $c$ and $u$, and zeros elsewhere, and $C_\iota^-$, whose residue $r$ holds $\omega^{-2r}$ in the fields $N+D^-[c,u,u]$, is fixed.
Let $Y^\pm$ also denote the fixed packed array with $Y^\pm[c,y]$ at the position $y$ of chunk $rG+c$ of a row; it has fewer bits than the labels of a row.
A sort of every chunk gives the pull-back $\psi^*Y^-$ (\cref{sec:blocks}), and $\psi^*Y^--Y^+$ holds the exponent $D^+[c,u,\psi_{rG+c}(u)]$ at the position $u$ of chunk $rG+c$, hence the number $rN+D^+[c,u,\psi_{rG+c}(u)]$ of a field.
A sort of these numbers together with all numbers in $[MN]$ marks the fields whose number occurs twice, a second sort removes the copies, and \cref{lem:residues} converts the word of the marks, in $\log^{O(1)}w$ operations in all.

To convert a row from a packed array, we employ a Bene\v{s} network inside the word, with fixed masks, that moves field $k$ of the label at $(x,y,rG+c)$ to the field $rN+E^+[c,y,k]$, because $\ell$ is a multiple of $f/L$.
\cref{lem:residues} converts the result.
The conversion back reverses these steps, in $O(\log w)$ operations.

The prime $p$ is found by testing $i2^{f/L}+1$ for $i=1,2,\dots$, and $\omega$, the masks, the tables and the words $C_\iota^\pm$ by exhaustive search, and the circuit of the primitive is computed in time $2^{O(m)}$, in all in time $2^{O(f/L)}+N^{O(1)}+2^{O(m)}=n^{o(1)}$.
\end{proof}

\ThmAlgebra*

\begin{proof}
By \cref{sec:reductions}, the keys are distinct, $w=\log^{1+\eps}n\le\log^3n$, and $\eps\ge\frac34$ for large $n$. If $w\ge\log^2n$, \cref{thm:main} applies. Otherwise, \cref{lem:rows} gives a row layout, hence a replay of gain $\Omega(d/s)$ (\cref{thm:algreplay}), and \cref{thm:sortreplay} gives the expected time
\begin{equation*}
O\Bigl(n\Bigl(\frac1\eps+\frac{\log^2n}{w}\cdot\frac sd\Bigr)\Bigr)=O\Bigl(n\Bigl(1+\frac{\log^2n}{w\log\log w}\Bigr)\Bigr)=O(n),
\end{equation*}
because $s/d=O(1/\log s)$, and $\log s=\Theta(\log\log w)$ with $\log\log w\ge\log\log\log n$. The fixed words take time $n^{o(1)}$, and the space is $O(n)$ words in expectation (\cref{rem:space}).
\end{proof}